%% file: main.tex
\documentclass{article}
\usepackage{graphicx} 

\usepackage[utf8]{inputenc}
\usepackage[T1]{fontenc}
\usepackage{lmodern}
\usepackage{microtype}        
\usepackage{graphicx} 

\usepackage{amsmath}
\usepackage{amssymb}
\usepackage{amsfonts}

\usepackage[margin=1in]{geometry}
\usepackage{setspace}
\usepackage[font=small,labelfont=bf,justification=justified,singlelinecheck=true]{caption}

\usepackage{booktabs}         
\usepackage{tabularx}         
\usepackage{array}            
\usepackage{enumitem}         
\usepackage{authblk}          

\usepackage[authoryear,round]{natbib}
\usepackage{hyperref}
\hypersetup{
    colorlinks=true,
    linkcolor=blue,
    citecolor=blue,
    urlcolor=blue
}

\title{How Students Adapt to Technological Change: \\Career Expectations and Human Capital Decisions\thanks{Any opinions presented in this paper represent the personal views of the authors and do not necessarily reflect the official policies or positions of their organizations.  Gemini AI models were used to assist data collection, analysis, and editorial writing.

}

}
\author[1,2,3]{R.\ Maria del Rio-Chanona\thanks{Correspondence should be addressed to R.\ Maria del Rio-Chanona (\href{mailto:m.delriochanona@ucl.ac.uk}{\texttt{m.delriochanona@ucl.ac.uk}}) and Alex Imas (\href{mailto:imasa@google.com}{\texttt{imasa@google.com}}).}}
\author[1,4]{Pedro Aldighieri}
\author[1,5]{Julian Jacobs}
\author[6]{Mihai Codreanu}
\author[1,7]{Alex Imas$^{\dagger}$}
\affil[1]{Google DeepMind}
\affil[2]{University College London}
\affil[3]{Complexity Science Hub Vienna}
\affil[4]{Northwestern University}
\affil[5]{University of Oxford}
\affil[6]{Google}
\affil[7]{University of Chicago}
\date{November 2026}

\begin{document}

\maketitle

\begin{abstract}
The rapid speed of AI advancement raised concerns about whether the labor market can adapt quickly enough. In this paper, we examine how students are adjusting their career expectations and university study choices in recent years. We combine PISA (Programme for International Student Assessment) surveys from more than 50 countries, recording detailed demographics and occupations 15-year-olds expect to hold at age 30, with public data on undergraduate applications from 20 countries. Since 2022, teenagers' career expectations have moved away from AI-exposed occupations, falling 6\% to 9\% per standard deviation of exposure. In particular, we find a sizable decline in Computer Science and IT, and increases towards occupations in engineering, law, healthcare and skilled trades. The changes in expectations out of Computer Science are led by richer students and boys. Changes in university applications are lagging expectations: AI exposure tracks broad shifts less strongly than in PISA, but  evidence from 2025 and 2026 suggests students are moving toward less AI-exposed degrees consistent with their beliefs. For example, in 2026, application shares in Computer Science fell by around a fifth relative to 2022, alongside rising demand for Engineering. These results suggest that entry-level workers adjust their human capital decisions in response to a changing economy. They also point to a new source of disparity: if more well-off students adjust earliest, and if these shifts align with future labor demand, the uneven adaptation could widen socioeconomic inequalities.
\end{abstract}

\vspace{0.5em}
\noindent{\small\textbf{Keywords:} AI, Education, Labor Markets, Employment, Inequality, Human Capital.}

\noindent{\small\textbf{JEL Classification:} J24, I23, O33.}

\section{Introduction}

As artificial intelligence (AI) capabilities advance and adoption spreads across workplaces, a central economic question is how quickly the supply of skills can adjust. Historically, structural transformation across occupations and sectors has been largely driven via cohort turnover, older workers retiring from declining fields and new entrants flowing into growing ones \citep{lee2006intersectoral, cortes2020dynamics, porzio2022human}. Nonetheless, accumulating human capital in a particular area is time-intensive, often requiring higher education or technical training \citep{becker1964human}. While occupational mobility and migration may help smoothen labor market shifts caused by technological change, the brunt of adaptation will depend on whether prospective workers anticipate how AI will alter the returns to expertise before they enter the labor force. If students foresee how expertise demand reallocate and adapt accordingly, then cohort reallocation can cushion the disruption and boost productivity.

Research shows that students consider expected wages when deciding which degree to pursue, as well as non-monetary factors such as personal interest, perceived job status, and their own skills \citep{beffy2012choosing, patnaik2021college}. For example, in an information experiment by \citet{wiswall2015determinants}, undergraduates updated their major choices after receiving accurate earnings data across fields, yet personal tastes and perceived ability still carried the largest weight. Students also consider their comparative skill advantage \citep{kirkeboen2016field}. Even when boys and girls perform equally well in math, girls often steer away from math-intensive fields when they score even higher in reading, which explains a big part of the gender gap in these subjects \citep{breda2019girls}. Finally, cultural norms and family background also play a role in teenagers' career aspirations \citep{sikora2012gender, mann2020dreamjobs, musset2018working}.  

Generative AI can influence study choices both because it may change wages and the non-monetary incentives. Like past technologies, it could erode the value of some skills while amplifying others, much as computers lowered demand for inventory clerks' record-keeping routine expertise while raising wages for accountants and their abstract tax knowledge \citep{autor2025expertise}. How AI affects enjoyment and meaning also depends on how it is used. When workers collaborate actively with AI to augment their work, experiments show that it can relieve routine tasks while preserving their sense of ownership and meaning, but passively delegating core tasks to AI can reduce intrinsic motivation, ownership, and meaning \citep{lee2026relying, wu2025human}. Similarly, because people often devalue outputs attributed to AI \citep{raj2026artificial, bellaiche2023humans} and judge heavy AI users as less competent \citep{reif2025evidence}, careers whose core tasks become widely automated may lose prestige even as other fields are increase their with AI tools.

While generative AI is likely to influence student choices, several other factors have also shaped the labor market since 2022. In particular, entry-level hiring and job postings in AI-exposed occupations\footnote{
There are multiple AI exposure measures in the literature, usually built in two ways. Theoretical AI exposure estimates capture the share of an occupation's tasks that AI could perform or speed up based on model capabilities \citep{eloundou2024gpts, gmyrek2025generative}. Alternatively, AI usage metrics track how workers actually deploy AI across occupations on real-world platforms, distinguishing between different levels of task automation \citep{handa2025economic, iscenko2026googlesaieconomy}.
}  stopped growing or declined over this period \citep{brynjolfsson2025canaries, chandar2026how, kleinteeselink2025generative}. Researchers are still debating the causes of this slowdown, and how much of it reflects AI rather than COVID-19 pandemic overhiring and the changing macroeconomic environment \citep{iscenko}, onboarding frictions from remote work \citep{lambert2026broken}, or broader disruptions from wars and trade tensions. Even though the cause remains contested, junior hiring has had widespread media coverage likely reaching prospective students and potentially shifting how they view different careers \citep{roose2025for, murray2025is, guardian2026nascent}. Regardless of how much of the current contraction stems from AI versus macroeconomic or news cycles, measuring how students respond when entry-level demand weakens helps us understand how quickly, and how unevenly, the future workforce can adapt to technological shocks.

Only a handful of studies have analyzed how students are adjusting their educational choices since the release of ChatGPT. In the United Kingdom, \citet{vossos2026artificial} examined university applications through 2025 using the exposure estimates of \citet{eloundou2024gpts} and found that students applied more to AI-exposed degrees. By contrast, studies in Finland \citep{domnisoru2026how} and Texas \citep{dodini2026degrees} documented falling undergraduate demand in heavily automated fields such as Computer Science by 2025, with \citet{dodini2026degrees} also finding that exposed graduates enrolled in graduate school at higher rates. These conflicting results likely reflect differences in measurement and timing. \citet{vossos2026artificial} relied on theoretical AI exposure estimates, whereas \citet{domnisoru2026how} used AI usage metrics \citep{handa2025economic} that separated automation from augmentation. Building on these studies, we test both AI exposure estimates and AI usage metrics across dozens of countries, tracking shifts through 2025 and, for early-reporting countries, into the 2026 admissions cycle.

In this paper, we combine global survey data on teenagers' career expectations with cross-country administrative records of undergraduate demand to examine how students of different demographics are adjusting. First, we use four waves of the OECD PISA survey from 2015 through 2025 across 59 countries and territories, pairing career expectations with composite test scores, gender, and socioeconomic status to study who adapts and towards which fields. Second, to test whether stated expectations translate into revealed choices, we collect publicly available university application records across 20 countries and territories from 2019 through 2025 (with 12 extending into 2026). For the subset of countries and territories publishing applicant demographics, we use gender records and socioeconomic proxies such as neighborhood participation quintiles and financial aid status to verify whether university sorting mirrors PISA. Finally, we link both datasets to theoretical exposure measures from the International Labour Organization generative AI index \citep{gmyrek2025generative}, which is coded natively in ISCO-08, and \citet{eloundou2024gpts}, alongside observed platform usage from Google's Gemini ATLAS \citep{iscenko2026googlesaieconomy} and the Anthropic Economic Index \citep{handa2025economic}, which separates automation from augmentation.

We find that both teenagers' career expectations and undergraduate demand shift away from Computer Science and Creative Arts toward Core Engineering occupations after 2022. In PISA, career expectations decline across all theoretical exposure estimates and AI usage metrics, falling 6\% to 9\% per standard deviation of exposure, with Computer Science, Creative Arts and Design, and Communications and Media dropping 7\% to 11\% per year. Higher-socioeconomic-status students, higher-scoring students, and boys lead the exit from Computer Science, redirecting toward Core Engineering. Other occupations that increase in student expectations were law, healthcare and skilled trades. In undergraduate applications, broad field shifts mirror PISA, with Computer Science falling 1\% per year through 2025 and accelerating to 5\% per year through 2026 among early-reporting countries (roughly 20\% below 2022 levels), Creative Arts and Design dropping 2.6\% per year, and Core Engineering expanding 3.9\% per year. Unlike PISA, however, theoretical AI exposure estimates usage metrics show no statistically significant relationship with university demand shifts, but strong qualitative evidence (especially when paired with automation indicators) of a shift. Across the countries publishing applicant demographics, gender records and socioeconomic proxies align with PISA, showing higher-socioeconomic-status students and men disproportionally exit from Computer Science, albeit it is unclear that is caused by AI or earlier shifts.

Our results show that the incoming labor force is already adjusting in the era of AI. Although other phenomena like widespread reports of declining entry-level software hiring and macroeconomic conditions obscure causal attribution to AI alone, two pieces of evidence suggest AI is playing a role in this shift: teenagers' career expectations decline with AI exposure even outside computing and IT, and undergraduate Computer Science declines deepen in 2026. Our results offer two takeaways. First, the pace of reallocation exceeds what prior studies find for modest expected-wage shifts alone \citep{wiswall2015determinants, beffy2012choosing}, suggesting that entry-level hiring risk, lower perceived status in automated work \citep{reif2025evidence}, and new opportunities to start businesses with AI may all accelerate adjustment while providing an empirical benchmark for future labor-market scenarios. Second, because higher-socioeconomic-status students and men may be adapting earliest, uneven speeds of adjustment could widen socioeconomic and gender inequalities if demand in automated fields continues to weaken.

\section{Methodology}
To measure how prospective workers reallocate career expectations in different countries, we use international student surveys on career expectations, national administrative records of university demand, and a set of external AI exposure estimates and AI usage metrics. 

\subsection{Data}

Our first dataset is the OECD Programme for International Student Assessment (PISA), which asks nationally representative samples of 15-year-old students, ``What kind of job do you expect to have when you are about 30 years old?'' Responses are given by students and then coded by team in each country (by local experts) to four-digit ISCO-08 occupations, alongside explicit undecided (``I don't know'') and vague responses. We pool the 2015, 2018, 2022, and 2025 waves, which survey 519{,}000 to 756{,}000 students globally per wave (424{,}000 to 516{,}000 per wave in our balanced 59-countries panel)\footnote{
PISA also fielded the question item in 2000, 2003, and 2006 under legacy ISCO-88 coding, omitted it in 2009 and 2012, and resumed it under ISCO-08 in 2015.
}. From the same survey, we extract gender, math, reading, and science scores, and socioeconomic status (OECD \texttt{ESCS}, a composite of parental education, parental occupation, and household possessions).

In terms of geographical coverage, PISA includes countries and territories across Europe, the Americas, Asia, and Oceania, though Africa remains underrepresented. Morocco is the only African country present since 2018, and none appear continuously since 2015. We standardize four-digit ISCO-08 codes across waves, retain valid one- to three-digit truncated responses via proportional reallocation against each country-wave's exact four-digit distribution,\footnote{
We use other country distributions when the target country has no four-digit reported codes for a given prefix.
} and drop Belgium, El Salvador, and Luxembourg because they reported only two-digit codes in 2025. After filtering for full timelines and valid ISCO-08 coding, we retain 74 countries and territories for 2022--2025, 68 for 2018--2025, and 59 across five continents for 2015--2025 (see Appendix~\ref{app:samples} for full source citations, licenses, country list, and filters). We focus our main analysis on these 59 countries, and verify robustness to national coding and mapping anomalies.\footnote{For example, a coding break in Indonesia where General Office Clerks (ISCO-08 code 4110) fell from 7.2\% in 2015 to 0.0\% in 2018 before increasing then back to 3.6\% in 2022 and 6.2\% in 2025, alongside a 2025 jump in three-digit shop salespersons (code 522, to 21.7\%). Non-occupational, vague, and missing codes (\texttt{97xx}--\texttt{99xx}) are stripped generically from valid-occupation denominators.}

Our second dataset draws on publicly available administrative records of university applications from 2019 through 2026. In many countries, university enrollment reflects a mix of student demand and university slot supply, since fixed seat caps and selective admissions can hide shifts in what students actually want to study. To capture a clearer signal of student demand before universities select applicants or ration places, we collect application---not enrollment--- records across degrees (ranked first-choice or total applications submitted).\footnote{
Total applications include the total number of applicants that put that degree in any of their ranked choices. Of course, there are still issues with this as students may respond to changes in the supply of seats.
}

Across our 2019--2025 university applications panel, we observe applications across 20 countries spanning Europe, Latin America, Asia, and Oceania (with 18 entering four-digit ISCO-08 regressions after excluding Ireland's and Australia's coarse mappings, and 12 also reporting early data through 2026). Since each country has its own admissions system, they have different reporting characteristics: some portals distinguish in-person from online degrees, track a fixed set of universities or programs over time, or separate domestic from international applicants. Wherever a portal reports these distinctions, we restrict the sample to in-person degrees, fixed university or program panels, and domestic applicants; where it does not, we use the aggregate series available. See Appendix~\ref{app:samples} for the complete list of primary data sources, institutional descriptions, and attribution notices, and Table~\ref{tab:app_country_qualifiers} for each country's data characteristics and coverage.

A subset of countries also publish applicant demographics that we can use: five countries report standardized 2019--2025 gender (Sweden, France, Mexico, the United Kingdom, and Japan's public universities), and two provide proxies for socioeconomic status. We compute field shares separately for women and men within each country. To examine socioeconomic sorting, we rely on country-specific proxies presented as individual case studies rather than a pooled index: neighborhood higher-education participation quintiles in the United Kingdom and means-tested financial aid status (\textit{boursiers}) in France (2019--2025). \footnote{
 We exclude Brazil from headline socioeconomic comparisons even though it publishes demographic breakdowns, because Brazil's 2024 quota reform (\textit{Lei 14.723/2023}) altered applicant eligibility rules mid-sample and left only one pre-reform post-2022 year.
 }

To compare undergraduate demand for degrees across countries, we harmonize the data into common fields of study and four-digit ISCO-08 occupations. Several European and Latin American countries  classify programs under UNESCO's International Standard Classification of Education (ISCED-F 2013) or related national numeric schemes, while many others report country-specific degree classes or program titles. To compare all countries, we aggregate programs into 10 broad fields of study. 

For occupation-level regressions, we construct a crosswalk based on the UNESCO ISCED-F 2013 classification that links 28 mutually exclusive narrow fields of study to their main four-digit ISCO-08 target occupations (we report the full mapping, details and robustness checks in the Appendix~\ref{app:crosswalk}, Table~\ref{tab:app_crosswalk}). We match university degrees only to occupations that typically require a university degree, namely managerial and professional jobs (ISCO-08 Major Groups 1 and 2), rather than technician or vocational work. Finally, we exclude coarse registries that are too aggregated to map cleanly to more than five occupations.

To check whether post-2022 field shifts reflect students leaving higher education rather than switching fields, we also construct cohort-adjusted university participation rates across the 19 countries with harmonized application participation series by dividing each country's domestic applicants or first-year entrants by the national 18-to-19-year-old population---pairing registered population counts from Eurostat (12 European countries) and ONS/UCAS  age-18 estimates (United Kingdom) with UN World Population Prospects 2024 for the remaining six non-European countries---and compare these trends against 15-year-olds' direct Bachelor's or higher educational expectations in PISA. We detail the construction and assumptions in Appendix~\ref{app:cohort_participation}.

We use both AI exposure estimates and AI usage metrics to disentangle AI's role. For AI exposure estimates, our main figures use the refined ILO generative AI index \citep{gmyrek2025generative} alongside its original 2023 version \citep{gmyrek2023generative} for comparison tables, which was published prior to PISA 2025 fieldwork. The index prompts large language models to score the extent to which generative AI can perform each official task natively in ISCO-08 and averages those task scores directly to the four-digit occupation level. This is of a big advantage to us since it can be natively compared with PISA data. Their methodology is closely related to the SOC-based exposure estimates of \citet{eloundou2024gpts}, which have served as the early standard in the literature, and the two correlate tightly across occupations \citep{delriochanona_ai_review}. For AI usage metrics, we use the Anthropic Economic Index \citep{handa2025economic}, derived from user interactions and separating automation (directive and feedback-loop task execution) from augmentation (iteration, validation, and learning), alongside public Google Gemini ATLAS occupational usage metrics \citep{iscenko2026googlesaieconomy} (intensive use and an automation proxy multiplying occupation-level intensive use by major-group automation share) in our comparison tables.\footnote{We note these metrics were created using privacy-preserving techniques as outlined in \cite{iscenko2026googlesaieconomy}, based on Gemini products including Gemini App, Search AI Mode, and Gemini API, and excluding enterprise usage. For more details and limitations of this data, please consult the original paper and website.} 

\subsection{Analysis and Identification}

Identifying the causal effect of generative AI on student demand is difficult because major events in the development of AI (e.g. the release of ChatGPT) coincided with other (macro-)economic or societal events (e.g.  post-COVID-19 labor market adjustments). In particular, there is evidence that hiring for software engineering and remote technology jobs surged during the COVID-19 pandemic and then contracted in entry-level postings after 2022, creating confounders that we cannot easily separate from AI adoption \citep{iscenko}. Our analysis is thus descriptive rather than causal. But two features in our design ask directly whether the observed career reallocation is consistent with AI exposure. First, we test whether demand shifts align with AI exposure and observed automation across the full range of occupations and not broad field buckets, and verify in PISA that the relationship persists outside computing and IT. Second, by tracking choices before and after 2022 (2015--2025 in PISA and 2019--2026 in university records), we can check directly for pre-2022 trends and see whether post-2022 declines merely mirror the 2022--2023 tech pullback or instead emerge or intensify through 2025 and 2026 as AI tools spread and improve.

Across our main analyses, we measure changes in shares as percentage shifts.\footnote{Specifically, we compute symmetric Davis--Haltiwanger percentage shifts, $g_{c,j,t_0\to t_1} = 200\,(s_{c,j,t_1} - s_{c,j,t_0})/(s_{c,j,t_1} + s_{c,j,t_0})$ \citep{davis1992gross}, which handle zero cells symmetrically and closely approximate log changes ($100\,\Delta\ln s$) for moderate shifts. In the PISA skill decomposition and administrative demographic, we report log-point changes ($100\,\Delta\ln s$) directly. Finally, for the PISA skill-profile split, we aggregate across countries using midpoint-normalized Poisson pseudo-maximum likelihood. Annualized percentage shifts divide the change in share by the average of the start and end shares and by the number of years in the window} To relate occupational reallocation to AI exposure, we estimate weighted regressions of the form
\begin{equation}
g_{c,j,t} = \alpha_{c,t} + \beta_t X_j + \varepsilon_{c,j,t},
\end{equation}
where $g_{c,j,t}$ is the percentage shift in occupation $j$'s share in country $c$ over period $t$ (relative to 2022 in event studies, or over pre- and post-2022 windows), $\alpha_{c,t}$ is a country-by-period fixed effect, and $X_j$ is occupation $j$'s AI exposure standardized to its 2022 baseline standard deviation. Within each PISA country, shares use official student survey weights; for undergraduate applications data, occupations mapped from degrees are weighted by their average share across the two periods being compared. Across countries, every country receives equal weight. In the occupation regressions, we cluster standard errors at the two-digit ISCO group level. For broad field and cross-country subgroup comparisons, we cluster at the country level.

Regardless of how much of the shift we can attribute to AI, understanding who changes expectations matters for future workforce composition and inequality. In PISA, we assign students within each country and wave to survey-weighted quartiles of socioeconomic status (\texttt{ESCS}, comparing post-2022 gaps against 2015--2022 pre-trends) and achievement (math, reading, and composite test scores), and we compare post-2022 gaps against 2015--2022 trends. 
To examine where students change expectations, we compare changes in socioeconomic status and composite test scores across destination fields of incoming students, decompose gender differences by math versus reading comparative advantage, and track the socioeconomic gap in Computer Science over 2015--2025. 

For the supplementary demographic checks in university applications, we compare 2019--2022 and 2022--2025 changes in log Computer Science shares by gender across the countries where we have data, and test for a post-2022 slope break in the annual socioeconomic gap separately for UK and France.

\section{Results}

\subsection{Global Youth Career Expectations in the Era of AI (PISA, 2015--2025)}
\label{sec:pisa_results}

\begin{figure}[htbp]
\centering
\includegraphics[width=\textwidth]{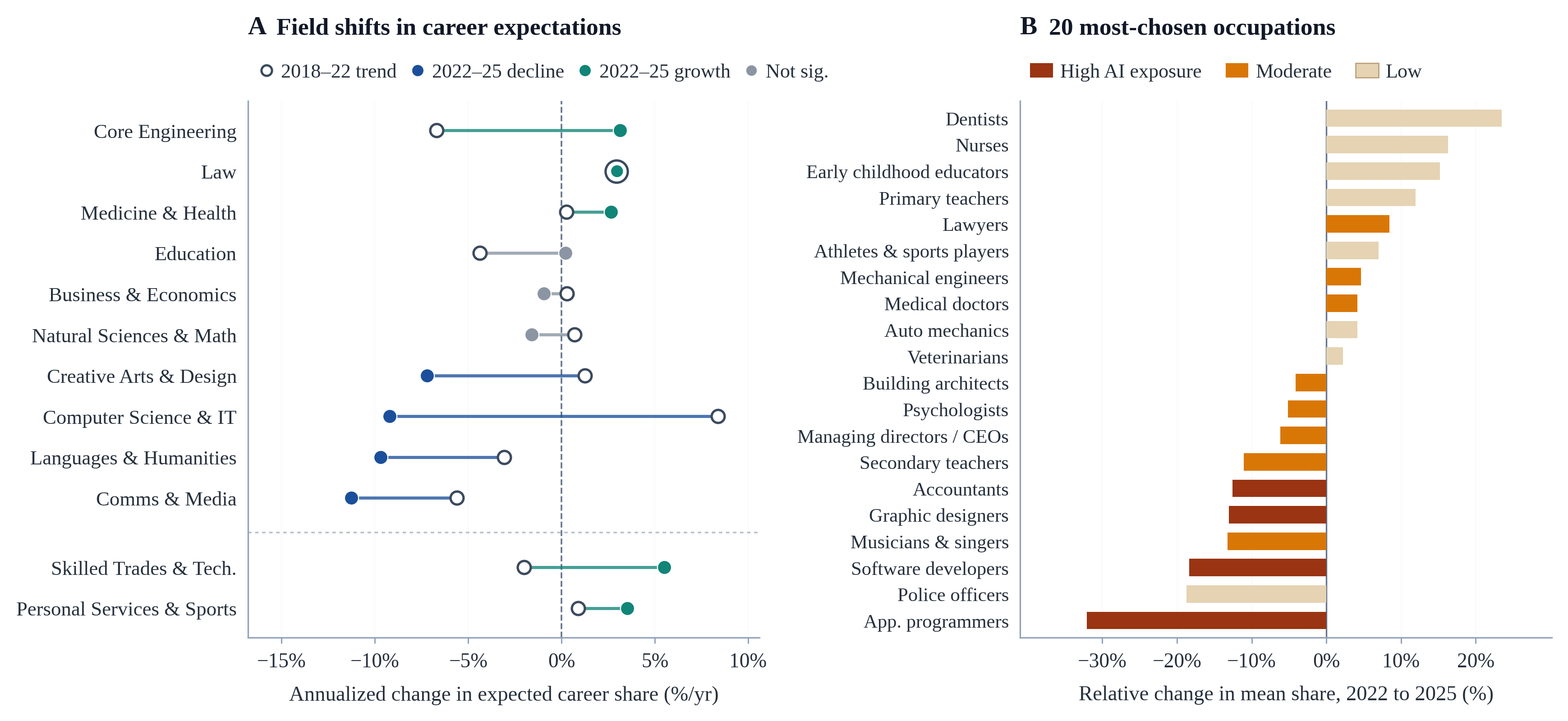}
\caption[Youth career expectations in PISA across broad fields and top occupations]{\textbf{Youth career expectations in PISA across broad fields and top occupations (2018--2025).} Equal-country-weighted, balanced 59-country PISA panel. \textit{Panel~A} compares annualized symmetric percentage shifts in expected career shares for 2018--2022 (hollow circles) and 2022--2025 (filled circles: navy for declines and teal for growth when 2022--2025 shifts are significant at $p < 0.05$, wild cluster bootstrap; grey otherwise); two non-college groups appear below the dotted line. \textit{Panel~B} shows 2022--2025 relative percentage changes in mean share for the 20 most-chosen four-digit ISCO-08 occupations, shaded by ILO (2025) generative AI exposure \citep{gmyrek2025generative}: high ($\ge 0.395$, burnt rust), moderate ($0.275$--$0.395$, amber), and low ($\le 0.275$, sand).}
\label{fig:pisa_headline}
\end{figure}

We start by examining how responses to the question ``What kind of job do you expect to have when you are about 30 years old?'' changed over time. Figure~\ref{fig:pisa_headline}a compares annualized percentage shifts across broad fields between 2018--2022 and 2022--2025. The largest reversal occurs in Computer Science and IT, where expected shares climbed from 4.6\% in 2018 to 6.2\% in 2022 before falling back to 4.7\% in 2025, a 24\% decline (9.2\% per year). This decline appears in 51 out of 59 countries. Conversely, expectations shifted toward physical, clinical, and licensed fields such as Core Engineering, skilled trades, healthcare, and Law. Figure~\ref{fig:pisa_headline}b zooms in on the 20 most popular occupations shaded by generative AI exposure \citep{gmyrek2025generative}. Across these careers, the largest drops concentrate in highly AI-exposed jobs (led by programmers, software developers, and graphic designers), while low-exposure, in-person roles such as dentists, nurses, and primary teachers grew the most. These patterns are robust to using longer pre-2022 windows.

\begin{figure}[htbp]
\centering
\includegraphics[width=0.8\textwidth]{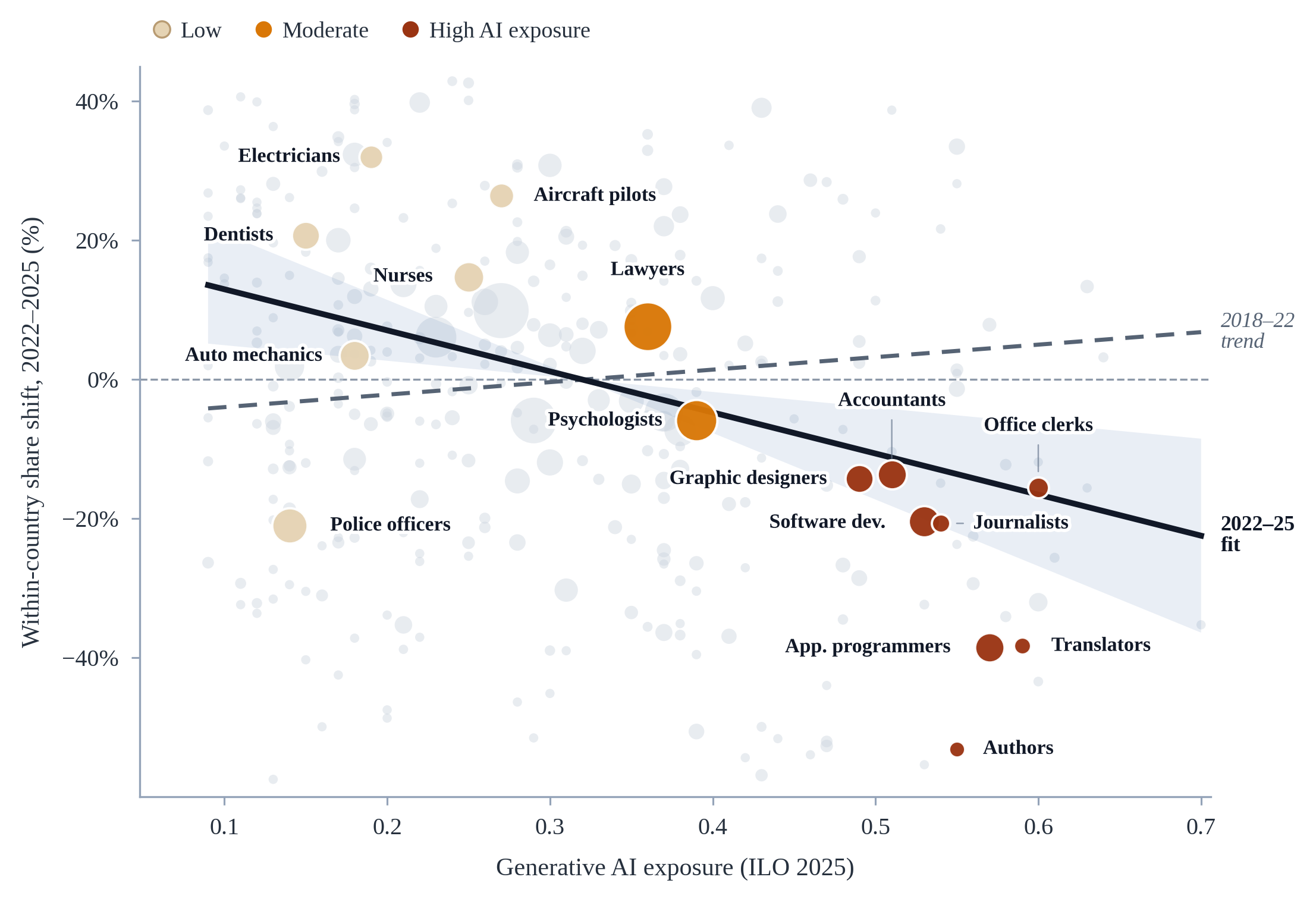}
\caption[Generative AI exposure and four-digit occupational shifts in PISA]{\textbf{Generative AI exposure and four-digit occupational shifts in PISA career expectations (2022--2025).} Country-fixed-effects demeaned symmetric percentage shifts across four-digit ISCO-08 occupations in the balanced 59-country PISA panel plotted against ILO (2025) generative AI exposure \citep{gmyrek2025generative}; circle area reflects midpoint occupation share, and highlighted occupations use the exposure tiers from Figure~\ref{fig:pisa_headline}. The solid black line and shaded band show the 2022--2025 weighted least squares fit and 95\% confidence interval (clustered at the two-digit ISCO-08 level); the dashed grey line shows the 2018--2022 pre-AI trend.}\label{fig:pisa_ilo_scatter}
\end{figure}

More formally, post-2022 shifts correlate well with generative AI exposure  (Figure~\ref{fig:pisa_ilo_scatter}): a one-standard-deviation increase in \cite{gmyrek2025generative} estimated exposure corresponds to a 7.3\% decline in expected career share at 30 years old declared between 2022 and 2025. We observe no statistically significant trend with this pre-2022. 

Table~\ref{tab:pisa_exposure_horserace} shows that this negative relationship holds across alternative AI exposure estimates and AI usage metrics, ranging from a 5.9\% decline per standard deviation for Google ATLAS intensive use \citep{iscenko2026googlesaieconomy} and 6.1\% for \citet{gmyrek2023generative} to 8.2\% for \citet{eloundou2024gpts} and about 9\% for Anthropic observed automation, with statistically insignificant pre-2022 placebos across all measures.\footnote{
These estimates remain robust when excluding Indonesia's office-clerk coding break and when dropping all information technology occupations.
}

As discussed before, this trend might be caused by factors other than AI, such as a post-COVID-19 slowdown in software hiring. To test whether declining Computer Science expectations occur only where entry-level technology labor markets tighten relative to senior roles, we link PISA to Eurostat employment and vacancy records across 29 European countries and compute the demographically adjusted young-minus-older (ages 15--34 versus 35--74) ICT employment wedge. The data show that while the career expectations for Computer Science decrease more where young ICT employment decreased as well, expectations still declined in 9 of the 10 countries where youth ICT employment (up to age 34) grew by at least 10\% between 2022 and 2025 (Appendix Table~\ref{tab:app_ict_hiring_robustness}).

\input{tab_pisa_exposure_horserace}

\subsubsection{Heterogeneity in Career Expectation Responses}
\label{sec:pisa_moderators}

\begin{figure}[h!]
\centering
\includegraphics[width=\textwidth]{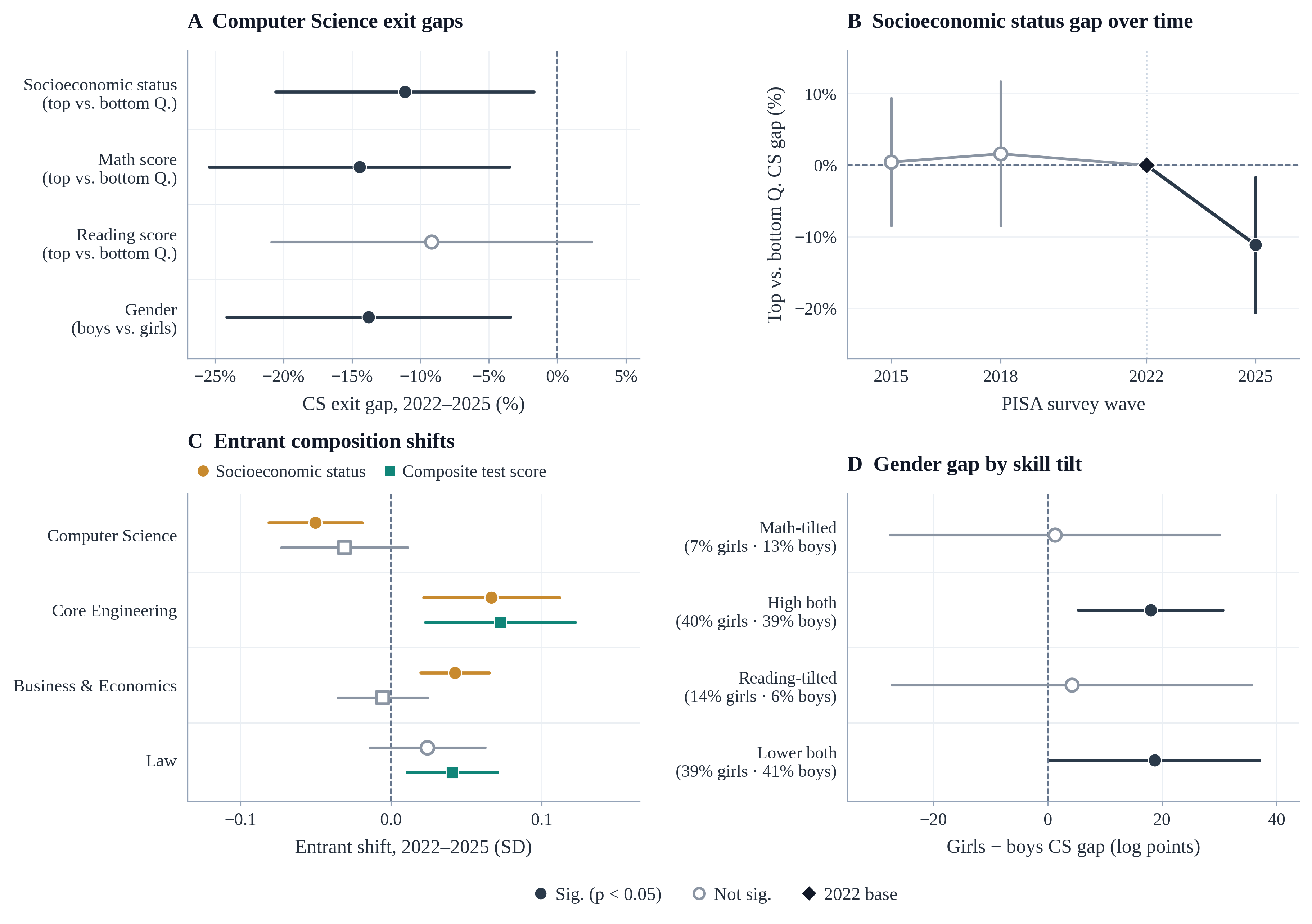}
\caption[Socio-demographic moderators of Computer Science exits in PISA]{\textbf{Who exits Computer Science, and where students move in PISA (2015--2025).} Equal-country-weighted, balanced 59-country PISA panel (58 for socioeconomic status, excluding Costa Rica). \textit{Panel~A} shows 2022--2025 group gaps in symmetric percentage shifts in Computer Science expectations (top minus bottom quartile for socioeconomic status, math, and reading; boys minus girls for gender). \textit{Panel~B} plots the top-minus-bottom quartile socioeconomic status gap in Computer Science relative to 2022. \textit{Panel~C} shows 2022--2025 changes in mean entrant socioeconomic status (OECD ESCS, amber circles) and composite test scores (teal squares) across four fields, in within-country SDs. \textit{Panel~D} shows the 2022--2025 girls-minus-boys gap in Computer Science shifts (log points) across within-country math-by-reading median splits, with 2022 gender shares below each label. Error bars denote 95\% confidence intervals (wild cluster bootstrap in Panels~A--C; jackknife in Panel~D); filled markers indicate $p < 0.05$, and hollow grey markers are non-significant.}
\label{fig:pisa_cs_moderators}
\end{figure}

As we have seen, Computer Science is the occupation in which students' expectations shift the most. In this section, we examine who is driving this shift by socioeconomic status, academic achievement, and gender variables. In Figure~\ref{fig:pisa_cs_moderators}a, we compare top and bottom quartiles of socioeconomic status, math and reading scores, and break down results by gender. Computer Science expectations fall across every demographic group, dropping roughly 1.5 times faster among higher-socioeconomic-status students than lower-socioeconomic-status peers (33\% versus 22\%), and nearly twice as fast among top-quartile math scorers as among bottom-quartile scorers (32\% versus 17\%). We see similar but non-significant trends for the shift in terms of reading scores. From 2015 to 2022, higher- and lower-socioeconomic-status students moved into Computer Science at roughly the same rate, and the two groups diverged only after 2022 (see in Appendix Figure~\ref{fig:app_pisa_demog_temporal}). 

To capture student outflows, we compare how student characteristics shift across other fields in Figure~\ref{fig:pisa_cs_moderators}c. Core Engineering gains both higher-socioeconomic-status and higher-scoring students as Computer Science loses higher-socioeconomic-status students, suggesting that these students may move into engineering. In contrast, Business and Economics draws higher-socioeconomic-status students with no statistically significant gain in test scores, while Law attracts slightly higher-scoring students with no definite shift in socioeconomic status.

Boys also exit Computer Science at twice the rate of girls overall, falling 28\% compared with 14\% for girls (Figure~\ref{fig:pisa_cs_moderators}a). To see whether academic comparative advantage explains this divergence, we split students by whether they score above or below the national median in math and reading (Figure~\ref{fig:pisa_cs_moderators}d; \citealp{breda2019girls}). Among math-tilted students (7\% of girls and 13\% of boys), both genders show nearly identical declines of around 30 log points, although the small female sample leaves the girls' estimate statistically imprecise, and reading-tilted students likewise show no statistically significant gender gap. Instead, the gender divergence concentrates in the two largest groups, namely students scoring high in both subjects and students scoring lower in both, where boys drop sharply (by 31 and 27 log points) while girls show no statistically significant change. Unlike the socioeconomic gap, however, girls had already been catching up in Computer Science expectations before 2022, so although both boys and girls reversed course afterward, girls' smaller decline may partly reflect ongoing gender balancing (Appendix Figure~\ref{fig:app_pisa_demog_temporal}).

Tracking the gap over all four PISA waves we consider seems to suggest that this divergence only started recently (Figure~\ref{fig:pisa_cs_moderators}b). Relative to 2022, the paired top-minus-bottom quartile difference in ESCS was flat before 2022 before dropping to $-11.1\%$ in 2025. Finally, we verify that neither the exposure regressions nor these demographic gaps are artifacts of rising career uncertainty (captured in the data by ``I don't know'' or vague replies that are not matched). Career uncertainty did rise from 10\% in 2018 to 18\% in 2022 and 20\% in 2025 (Appendix Figure~\ref{fig:app_pisa_uncertainty}). However, across all students, uncertainty moved evenly by socioeconomic status and math achievement, and while boys saw a small relative rise in vague replies (Appendix Figure~\ref{fig:app_pisa_uncertainty}B), the magnitude is too small to account for the Computer Science exit.

\subsection{University Applications (2019--2026)}
\label{sec:admin_results}

\begin{figure}[htbp]
\centering
\includegraphics[width=0.9\textwidth]{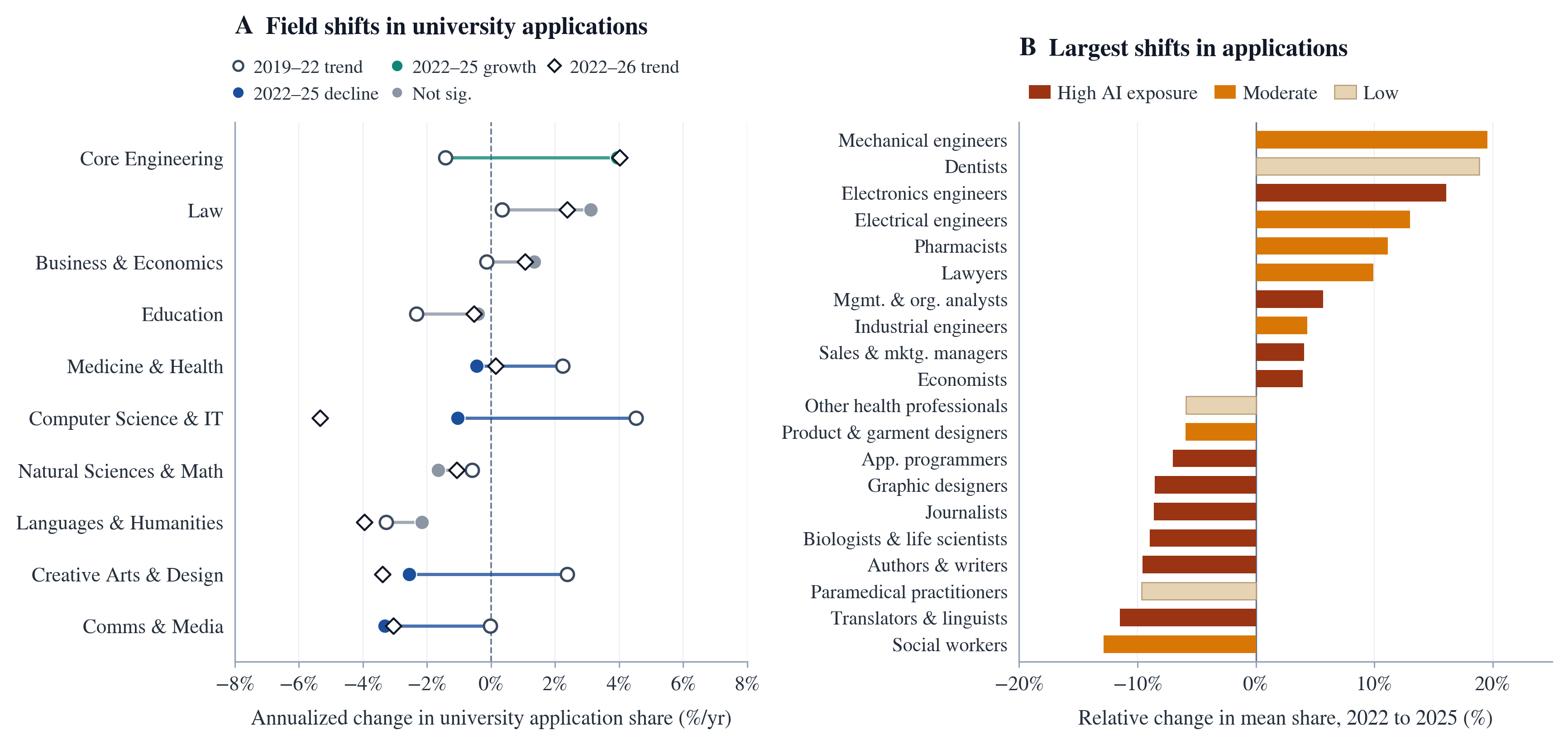}
\caption[University application shifts across fields and occupations]{\textbf{University application shifts across fields and occupations (2019--2026).} \textit{Panel~A} compares annualized symmetric percentage shifts before (2019--2022, hollow circles) and after 2022 (2022--2025, filled circles) across 20 balanced countries with equal weights; white diamonds show 2022--2026 annualized shifts for the 12 early-reporting countries. Filled circles indicate statistically significant trend breaks ($p < 0.05$, wild cluster bootstrap) for declines (navy) and growth (teal), and grey marks flat fields. \textit{Panel~B} shows relative share changes (2022--2025) for the 10 largest gainers and 10 largest decliners among major four-digit ISCO-08 occupations ($\ge 0.8\%$ of 2022 demand, across 18 balanced countries), shaded by four-digit ILO (2025) generative AI exposure \citep{gmyrek2025generative} using the same tiers as Figure~\ref{fig:pisa_headline}: high ($\ge 0.395$, burnt rust), moderate ($0.275$--$0.395$, amber), and low ($\le 0.275$, sand). Overall, university applications mirror teenage career expectations, shifting out of high-exposure computing, creative, and communications fields and into Core Engineering.}
\label{fig:admin_reallocation_dynamic}
\end{figure}

In this section, we look at evidence from university applications, to check if the changes in career expectations also translate into revealed preferences of students for university degrees. We find that the results are in line with what we observed in the previous section. As can be seen in Figure~\ref{fig:admin_reallocation_dynamic}a, Computer Science and Creative Arts demand declined in comparison to the trends before 2022, and engineering demand increasing. This is important, as even though the 15-year-olds surveyed in PISA 2025 will not apply to university until 2027 or 2028, older cohorts entering university in 2025 and 2026 applied between late 2024 and mid-2026. This provides evidence on how adaptation to technological change (AI) may already be happening. To make this more specific, CS falls by about 1\% per year through 2025 (from positive growth), and early evidence shows that the decline is accelerating even more to 5.4\% in 2026 per year\footnote{
Part of this steeper 2026 pace reflects sample composition, because the 12 early-reporting countries were already contracting faster through 2025 than the remaining eight. If we hold the 12 countries fixed, Computer Science applications stay broadly flat through 2024 before falling roughly 10\% in 2025 and another 12\% in 2026, with 10 of the 12 countries declining.
}. Creative Arts declines by about 2.6\% per year. Core Engineering absorbs some of the excess, increasing by about 3.9\% per year, while Law and Business and Economics both increase only marginally more than before, at about 3.1\% and 1.3\% per year. In Figure~\ref{fig:admin_reallocation_dynamic}b, we show the largest changes occupations, which again show increases in many engineering occupations, decreases in writing and communication, as well as evidence of increases in at least some healthcare, law, and economics degrees. 

\begin{figure}[htbp]
\centering
\includegraphics[width=0.9\textwidth]{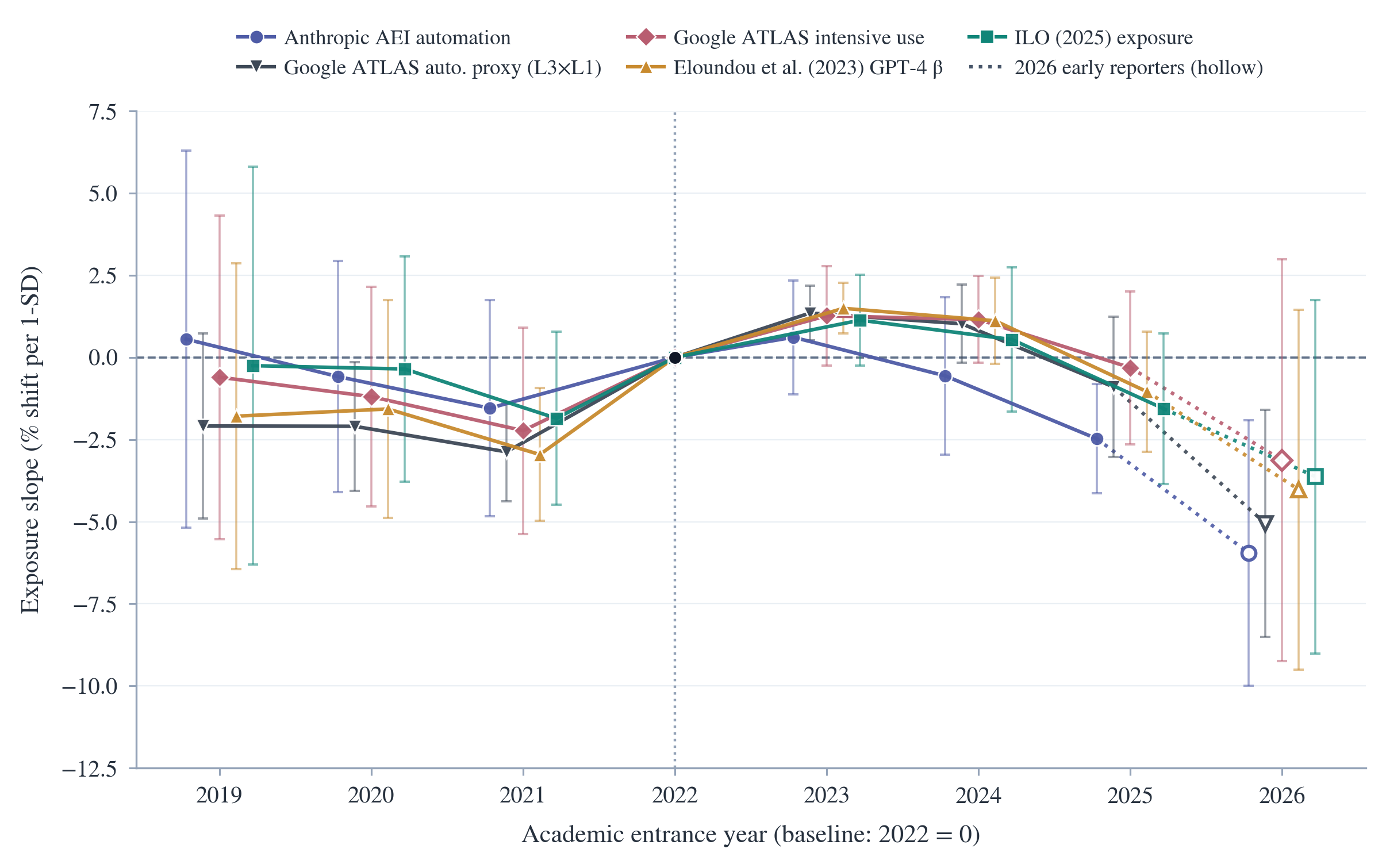}
\caption[Event study across AI exposure estimates and AI usage metrics in university applications]{\textbf{Event study for the relationship between AI exposure and university applications (2019--2026).} Equal-country-weighted, country-fixed-effects WLS slopes of symmetric percentage share shifts (baseline $2022 = 0$, marked by the vertical dotted line) on five standardized four-digit ISCO-08 measures across the balanced 18-country panel (solid lines, filled markers, 2019--2025), extended via dotted lines and hollow markers to 2026 for the 12 early-reporting countries: Anthropic Economic Index automation breadth (indigo circles), Google ATLAS automation proxy multiplying occupation-level intensive use by major-group automation share (slate downward triangles), Google ATLAS intensive use (rose diamonds), Eloundou et al.\ (2024) GPT-4 $\beta$ (amber triangles), and ILO (2025) exposure (teal squares). Error bars show 95\% confidence intervals clustered at the two-digit ISCO-08 level.}
\label{fig:admin_aei_dynamic_did}
\end{figure}

When we plot the dynamic event study of the relationship between exposure and  university demand over time in Figure~\ref{fig:admin_aei_dynamic_did},  we find no systematic evidence of large immediate impacts since 2022. However, evidence seems suggestive of a later impact in university applications in 2025 and 2026 (more evidence in Appendix Table~\ref{tab:admin_exposure_horserace}). Neither \citet{eloundou2024gpts}, \citet{gmyrek2025generative}, nor \citet{iscenko2026googlesaieconomy} intensive use predicts statistically significant changes between 2022 and 2025, albeit the results are indicative of potential shifts in recent years, particularly in 2026. Taken at face value, the 5 indicators we are plotting are showing demand falling by about 3.1\%--6.0\% per standard deviation in 2026. Encouragingly, the pre-trends are roughly flat and the immediate period from 2021 onward shows no impacts, which suggests the impacts seen in 2025 and 2026 are not driven by COVID-19, but could be by the recent improvement in AI Agentic capabilities).

As a robustness check, we tested whether these changes in field shares reflect students skipping university altogether (Appendix~\ref{app:cohort_participation}, Appendix Figure~\ref{fig:app_extensive_margin_admin_vs_pisa}). Across the 19 countries in our audited participation sample, cohort-adjusted participation shows no statistical decline between 2022 and 2025, with early-reporting 2026 registries similarly flat. Direct university expectations among 15-year-olds in PISA (expecting a Bachelor's degree or higher) likewise show no statistically significant post-2022 collapse. Together, both datasets rule out large aggregate exits from higher education as the driver of the field reallocation shown above, even if modest subgroup shifts toward skilled trades or vocational tracks remain possible.

Applicant demographics in university applications point in a similar direction as the socioeconomic and gender patterns in PISA, though small samples and pre-existing trends limit what we can conclude (Appendix Table~\ref{tab:app_admin_demographics}). In the United Kingdom and France, where portals publish socioeconomic proxies, Computer Science applications drop roughly 18 log points more among higher- than lower-socioeconomic-status applicants between 2022 and 2025, with a significant break at 2022 in the United Kingdom but not in France. Destination fields such as Core Engineering and Business and Economics show mixed socioeconomic shifts with no statistically significant breaks in either country. On gender, the five countries whose portals report applications by gender (Sweden, France, the United Kingdom, Mexico, and Japan) show that Computer Science shares fall about 19 log points more for men than for women between 2022 and 2025. As in PISA, however, women were already gaining share in Computer Science before 2022 in four of these five countries, so we treat the administrative demographic patterns as descriptive support rather than a sharp break at 2022.

\section{Discussion}

This paper shows that both teenagers' career expectations and undergraduate study choices have shifted noticeably since 2022. We see a contraction in Computer Science and Creative Arts and Design and an increase in Engineering. On average, 15-year-olds in 2025 are 24\% less likely to expect a career in Computer Science and 16\% less likely to expect one in Creative Arts and Design in 2025 than in 2022. In undergraduate applications, Computer Science falls 1 percentage point per year through 2025 and reaches roughly 20\% below 2022 levels among early-reporting countries in 2026, while Creative Arts and Design drops 2.6 percentage points per year. Over the same period, students increase expectations toward Core Engineering in both PISA and university demand, alongside gains in Law and healthcare in PISA. We cannot attribute these shifts causally to AI since this period followed COVID-19 crisis and other shifts in macroeconomic environment, not just in the US \citep{iscenko} but also around the world. However, the fact that a lot of these trends were more pronounced in 2026, as well as contractions in occupations other than Computer Science whose tasks are more likely to be showing high AI use \citep{iscenko2026googlesaieconomy, codreanu2026aiscienceearlyinsights} and  media attention in this area \cite{roose2025for,guardian2026nascent}, suggests that AI may be driving part of this adjustment.

The shifts in career expectations depend on socioeconomic status and gender. In PISA, Computer Science loses higher-socioeconomic-status students without a statistically significant drop in average test scores, whereas Core Engineering gains both higher-socioeconomic-status and higher-scoring students, and Business and Economics draws higher-socioeconomic-status students with no sizable change in average test scores. Boys also exit Computer Science faster than girls, yet this may be due to a pre-existing trend. University application records cover demographics in only a handful of countries, and while they point in the same direction for both socioeconomic status and gender, small samples and pre-2022 gender trends make them only anecdotal support.

Our results are consistent with several explanations, including human capital investment, comparative advantage, and differences in AI exposure and attitudes. While we cannot pinpoint the specific mechanisms, heterogeneity results align in that higher-achieving students are more likely to redirect toward core engineering \citep{kirkeboen2016field}, while for business, higher socioeconomic status may raise expected returns through better access to networks and capital \citep{zimmerman2019elite, levine2017smart}. Moreover, higher income correlates with greater AI awareness and usage \citep{bick2026rapid, pew2025ai}. Our application results show different patterns than \citet{vossos2026artificial}, who find rising UK applications to AI-exposed degrees through 2025. This difference likely reflects timing and measurement, as \citet{vossos2026artificial} average across the 2023--2024 peak and rely on \citet{eloundou2024gpts} task exposure, whereas our 2025--2026 data and observed AI usage capture the subsequent contraction. Both our approach and findings align with studies of Finland and Texas that rely on usage-based exposure measures and document falling demand for computer science and other AI-exposed fields by 2025 \citep{domnisoru2026how, dodini2026degrees}.

The natural follow-up question is whether the incoming labor force is adapting fast enough. Among early-reporting countries, 2026 Computer Science applications are already roughly 13\% below their 2019 pre-COVID-19 level. Relative to 2022, applications are down roughly 20\%, matching the scale of some of the descriptive decline in young U.S.\ software developer employment \citep{brynjolfsson2025canaries}. If demand rebounds, as it did after the 2000 dot-com bust, it could lead to a cobweb cycle and a future shortage of Computer Science graduates \citep{freeman1976cobweb, bound2015recruitment}.\footnote{
In a cobweb cycle, fewer students enroll during a downturn, so too few graduate three to four years later once hiring recovers. The resulting shortage pushes up wages, attracting a new wave of students and causing supply to swing back and forth around demand.
} If instead hiring stabilizes around its current level, student supply is already adjusting fast enough, leaving only a temporary graduate glut while earlier cohorts finish their degrees. Yet even in this scenario our results show that since higher-socioeconomic-status students are the first to move, there could be an increase in inequality. Information from family networks and access to capital may help students move from Computer Science into Engineering or pursue careers in Business, and these advantages are hard to address directly. Even so, policymakers could consider policies like targeted financial aid, income-contingent loans, and more career guidance for lower-socioeconomic-status students.

As AI capabilities increase, students will keep adjusting how they prepare for work, and new disciplines are likely evolve in turn. Mathematics is a recent example, where AI advances and high-profile claims around major open problems have both raised concerns among mathematicians about how the discipline will evolve and motivated efforts to build collaborative workflows around framing questions, conceptual understanding, and machine-verified discovery \citep{quanta2025math, quanta2026tao, codreanu2026aiscienceearlyinsights}. While mathematicians remain essential for advancing the discipline, uncertainty around these rapid advances may still affect undergraduate demand. Changes in other fields, like Mathematics, can therefore provide a cleaner empirical test of AI's influence, since it does not face the COVID-19 overhiring and interest-rate confounders that complicate software engineering.

\bibliography{references}

\clearpage
\appendix

\section{Data Description, Sample Construction, and Country Coverage}
\label{app:samples}

In this Appendix, we document the paper's data collection, construction, and harmonization. Table~\ref{tab:app_country_qualifiers} reports country-by-country institutional qualifiers across our 20 university application countries and the full 59-country PISA roster. Full bibliographic details and portal URLs for all sources are listed in the references.

\subsection{International Surveys, Labor-Market, Population, and AI Exposure Data}

\begin{itemize}[leftmargin=1.4em, itemsep=0.25em]
\item \textbf{OECD PISA:} Student career expectations and sociodemographic covariates come from the 2015, 2018, 2022, and 2025 waves of the Programme for International Student Assessment (PISA), published as de-identified public-use files by the Organisation for Economic Co-operation and Development, an intergovernmental economic organization \citep{oecd2016pisa2015, oecd2019pisa2018, oecd2023pisa2022, oecd2026pisa2025}.
\item \textbf{European ICT Employment and Job Vacancies:} Annual counts and age shares of employed ICT specialists (ages 15--34 and 35--74) and quarterly Information and Communication (NACE Rev.~2 Section~J) job vacancy rates are obtained from Eurostat, the statistical office of the European Union \citep{eurostat_ict, eurostat_jvs}.
\item \textbf{Cohort Population Denominators:} Global population estimates (2015--2023) and projections (2024--2026) for 18-to-19-year-olds come from the United Nations Department of Economic and Social Affairs Population Division \citep{un2024wpp}, cross-checked across European systems using registered population counts from Eurostat \citep{eurostat_pop}.
\item \textbf{Occupational Crosswalks and AI Exposure Data:} Occupational task tables and code crosswalks come from the U.S.\ Department of Labor's O*NET 29.1 database \citep{onet2024database}, the U.S.\ Bureau of Labor Statistics 2010 SOC to ISCO-08 crosswalk \citep{bls2012crosswalk}, and the UNESCO Institute for Statistics ISCED-F 2013 classification \citep{unesco2015iscedf}. External AI exposure estimates and AI usage metrics come from the International Labour Organization \citep{gmyrek2023generative, gmyrek2025generative}, \citet{eloundou2024gpts}, the Anthropic Economic Index \citep{handa2025economic}, and Google's public AI \& Economy ATLAS v1.0 release \citep{iscenko2026googlesaieconomy}.
\end{itemize}

\subsection{University Applications Data}

For administrative university records, we evaluate each national portal against four desired institutional criteria: (i) it measures unrationed first-choice applications before seat caps bind; (ii) it has broad national university coverage while excluding online and distance education tracks; (iii) it excludes international applicants so visa or tuition shocks do not contaminate domestic field shifts; and (iv) it arises from a strategyproof allocation mechanism (such as deferred acceptance with generous or uncapped preference lists). Table~\ref{tab:app_country_qualifiers} documents how each country fares against these criteria.

Across our audited administrative panel, we cover \textbf{20 application countries} for which we observe applications rather than realized enrollments (Australia, Brazil, Colombia, Cyprus, Denmark, El Salvador, Finland, France, Greece, Hong Kong, Hungary, Ireland, Japan, Mexico, Norway, Portugal, Slovenia, Spain, Sweden, and the United Kingdom).

\begin{itemize}[leftmargin=1.4em, itemsep=0.25em]
\item \textbf{University Application Data Sources (20 countries):}
  \begin{itemize}[leftmargin=1.2em, itemsep=0.15em]
    \item \textbf{Australia (AUS):} Obtained from the Australian Government Department of Education (DoE) \textit{Undergraduate Applications, Offers and Acceptances} statistical appendix (Table~A4.1, covering all Tertiary Admissions Centres and direct Commonwealth-supported applications across broad ASCED fields) \citep{aus_doe}.
    \item \textbf{Brazil (BRA):} Obtained from the federal Ministry of Education (\textit{Minist\'erio da Educa\c{c}\~ao}, MEC) and its national educational statistics institute (INEP) via the public SISU (\textit{Sistema de Sele\c{c}\~ao Unificada}) open-data portal covering federal and participating public universities \citep{bra_mec_sisu}.
    \item \textbf{Colombia (COL):} Obtained from the national Ministry of Education (\textit{Ministerio de Educaci\'on Nacional}, MEN) through its centralized national higher-education information system (SNIES), covering both public and private institutions \citep{col_men_snies}.
    \item \textbf{Cyprus (CYP):} Obtained from the national Ministry of Education, Sport and Youth (MOEC) Examinations Service, which publishes official Pancyprian Examination pre-exam and seat-allocation statistical bulletins covering the country's public universities \citep{cyp_moec}.
    \item \textbf{Denmark (DNK):} Obtained from the Danish Agency for Higher Education and Science (\textit{Uddannelses- og Forskningsstyrelsen}), the government agency administering Denmark's national coordinated admissions clearinghouse (\textit{Den Koordinerede Tilmelding}, KOT) \citep{dnk_ufsn_kot}.
    \item \textbf{El Salvador (SLV):} Obtained from the Office of Academic Affairs (\textit{Secretar\'ia de Asuntos Acad\'emicos}, SAA) of the \textit{Universidad de El Salvador} (UES), the country's sole public national university \citep{slv_ues_saa}.
    \item \textbf{Finland (FIN):} Obtained from Education Statistics Finland (\textit{Vipunen}), the official national higher-education statistics service jointly operated by the Finnish National Agency for Education (\textit{Opetushallitus}) and the Ministry of Education and Culture \citep{fin_vipunen}.
    \item \textbf{France (FRA):} Obtained from the French Ministry of Higher Education and Research (\textit{Minist\`ere de l'Enseignement sup\'erieur et de la Recherche}, MESR) via the open-data release of \textit{Parcoursup}, France's national undergraduate admissions platform \citep{fra_mesr_parcoursup}.
    \item \textbf{Greece (GRC):} Obtained from the Hellenic Ministry of Education, Religious Affairs and Sports (YPAITHA), which publishes annual Panhellenic examination cutoff and candidate preference statistics across all civilian public universities \citep{grc_ypaitha}.
    \item \textbf{Hong Kong (HKG):} Obtained from the Joint University Programmes Admissions System (JUPAS), the centralized local admissions clearinghouse for Hong Kong's publicly funded universities \citep{hkg_jupas}, supplemented by statistical series from the University Grants Committee (UGC), the government advisory body overseeing publicly funded higher education \citep{hkg_ugc}.
    \item \textbf{Hungary (HUN):} Obtained from the Educational Authority (\textit{Oktat\'asi Hivatal}), the national government agency operating Hungary's centralized higher-education admissions portal (\textit{Felvi.hu}) across public, church, and state-funded private institutions \citep{hun_felvi}.
    \item \textbf{Ireland (IRL):} Obtained from the Central Applications Office (CAO), the centralized national admissions clearinghouse processing undergraduate applications for Irish higher-education institutions, using its 1~February and 1~July statistical releases \citep{irl_cao_stats} and annual Board of Directors' Reports \citep{irl_cao_reports}.
    \item \textbf{Japan (JPN):} Drawn from two complementary national agencies: broad all-university application series come from the Ministry of Education, Culture, Sports, Science and Technology (MEXT) School Basic Survey via Japan's official government statistics portal (e-Stat) \citep{jpn_mext_estat}, while narrow department-level and gender-disaggregated series for national and public universities come from the National Institution for Academic Degrees and Quality Enhancement of Higher Education (NIAD-QE), an independent national quality-assurance and statistical agency \citep{jpn_niadqe}.
    \item \textbf{Mexico (MEX):} Obtained from the National Association of Universities and Higher Education Institutions (\textit{Asociaci\'on Nacional de Universidades e Instituciones de Educaci\'on Superior}, ANUIES), a non-governmental association compiling annual statistical yearbooks across Mexico's public and private higher-education institutions \citep{mex_anuies}.
    \item \textbf{Norway (NOR):} Obtained from the Norwegian Directorate for Higher Education and Skills (HK-dir), a government directorate that operates Norway's centralized admissions clearinghouse (\textit{Samordna opptak}) and the national Database for Statistics on Higher Education (DBH) \citep{nor_hkdir_dbh}.
    \item \textbf{Portugal (PRT):} Obtained from the Directorate-General for Higher Education (\textit{Dire\c{c}\~ao-Geral do Ensino Superior}, DGES), the government agency administering Portugal's national public higher-education access competition (\textit{Concurso Nacional de Acesso}) \citep{prt_dges}.
    \item \textbf{Slovenia (SVN):} Obtained from the Ministry of Higher Education, Science and Innovation via Slovenia's centralized electronic higher-education application portal (eVS) \citep{svn_evs}, alongside tertiary enrollment statistics from the Statistical Office of the Republic of Slovenia (SURS), the national statistical office \citep{svn_surs}.
    \item \textbf{Spain (ESP):} Obtained from the Spanish Ministry of Science, Innovation and Universities (\textit{Ministerio de Ciencia, Innovaci\'on y Universidades}) via its Integrated University Information System (SIIU), covering all public campus universities \citep{esp_siiu}.
    \item \textbf{Sweden (SWE):} Obtained from the Swedish Council for Higher Education (\textit{Universitets- och h\"ogskoler\aa det}, UHR), the national government agency managing Sweden's centralized university admissions system \citep{swe_uhr}.
    \item \textbf{United Kingdom (GBR):} Obtained from the Universities and Colleges Admissions Service (UCAS), an independent UK charity operating the national undergraduate admissions clearinghouse, using its End of Cycle 2025 cumulative 2019--2025 sector CSV releases \citep{gbr_ucas_2025}.
  \end{itemize}
\end{itemize}

\noindent\textbf{Disclaimers and Attribution Notices.}
This paper includes adaptations of original works by the OECD \citep{oecd2016pisa2015, oecd2019pisa2018, oecd2023pisa2022, oecd2026pisa2025}. \textit{This is an adaptation of an original work by the OECD. The opinions expressed and arguments employed in this adaptation should not be reported as representing the official views of the OECD or of its Member countries.} All national university admissions and enrollment analyses rely exclusively on publicly released, aggregate, non-personal statistics used strictly for non-commercial academic research. Copyright and attribution for all national datasets remain with the respective ministries, statistical offices, university associations, and admissions authorities cited above; raw third-party source files are not redistributed and remain subject to each publisher's original terms of use (including CC~BY~4.0 for UCAS Data \& Analysis CSVs and non-commercial and attribution terms for JUPAS/UGC and Oktat\'asi Hivatal/Felvi.hu).

\begin{table}[htbp]
\centering
\scriptsize
\setlength{\tabcolsep}{4.0pt}
\caption{Institutional Qualifiers Across Audited University Systems and Complete PISA Country Roster}
\label{tab:app_country_qualifiers}
\begin{tabularx}{\textwidth}{p{2.3cm}p{1.9cm}Xp{2.2cm}p{2.9cm}}
\toprule
\textbf{Country} & \textbf{Demand Signal} & \textbf{Sector, Coverage \& Modality} & \textbf{Domestic Only?} & \textbf{Exhibits} \\
\midrule
\multicolumn{5}{l}{\textit{Panel A: Audited University Application Countries (20 countries)}} \\
Australia (AUS) & Highest-pref.\ apps & Public \& direct (all state portals); broad fields & Yes (domestic) & Fig.~\ref{fig:admin_reallocation_dynamic}A \\
Brazil (BRA) & Total apps & Public only ($\sim$44--53\% public seats); in-person, fixed panel & No (pooled) & Figs.~\ref{fig:admin_reallocation_dynamic}, \ref{fig:admin_aei_dynamic_did}; Tab.~\ref{tab:admin_exposure_horserace} \\
Colombia (COL) & Total apps & Public \& private ($\sim$60\% in-person admits); in-person & No (pooled) & Figs.~\ref{fig:admin_reallocation_dynamic}, \ref{fig:admin_aei_dynamic_did}; Tab.~\ref{tab:admin_exposure_horserace} \\
Cyprus (CYP) & Total apps & Public only (all 2 public univs.); in-person, fixed panel & Mostly (Greek exam) & Figs.~\ref{fig:admin_reallocation_dynamic} ('26), \ref{fig:admin_aei_dynamic_did} ('26); Tab.~\ref{tab:admin_exposure_horserace} \\
Denmark (DNK) & First-choice apps & Public ($\sim$100\% national); in-person, fixed panel & No (pooled) & Figs.~\ref{fig:admin_reallocation_dynamic} ('26), \ref{fig:admin_aei_dynamic_did} ('26); Tab.~\ref{tab:admin_exposure_horserace} \\
Spain (ESP) & First-choice apps & Public only (all 47 public in-person univs.) & No (pooled) & Figs.~\ref{fig:admin_reallocation_dynamic}, \ref{fig:admin_aei_dynamic_did}; Tab.~\ref{tab:admin_exposure_horserace} \\
Finland (FIN) & First-choice apps & Public (100\% national); domestic-lang.\ in-person & Mostly (Fin./Swe.) & Figs.~\ref{fig:admin_reallocation_dynamic} ('26), \ref{fig:admin_aei_dynamic_did} ('26); Tab.~\ref{tab:admin_exposure_horserace} \\
France (FRA) & Total apps & Public \& private (45\% in-person apps); fixed panel, excl.\ health & No (pooled) & Figs.~\ref{fig:admin_reallocation_dynamic}, \ref{fig:admin_aei_dynamic_did}; Tabs.~\ref{tab:admin_exposure_horserace}, \ref{tab:app_admin_demographics} \\
United Kingdom (GBR) & Total apps & Public \& private ($\sim$100\% national portal) & Yes (UK-domiciled) & Figs.~\ref{fig:admin_reallocation_dynamic}, \ref{fig:admin_aei_dynamic_did}; Tabs.~\ref{tab:admin_exposure_horserace}, \ref{tab:app_admin_demographics} \\
Greece (GRC) & First-choice apps & Public only (100\% civilian public, in-person); fixed panel & Yes (national exam) & Figs.~\ref{fig:admin_reallocation_dynamic} ('26), \ref{fig:admin_aei_dynamic_did} ('26); Tab.~\ref{tab:admin_exposure_horserace} \\
Hong Kong (HKG) & Top-3 choices & Publicly funded (all 9 univs.); in-person, fixed panel & Yes (100\% local) & Figs.~\ref{fig:admin_reallocation_dynamic} ('26), \ref{fig:admin_aei_dynamic_did} ('26); Tab.~\ref{tab:admin_exposure_horserace} \\
Hungary (HUN) & First-choice apps & Public, church \& private state-funded full-time & Mostly (state-aid) & Figs.~\ref{fig:admin_reallocation_dynamic} ('26), \ref{fig:admin_aei_dynamic_did} ('26); Tab.~\ref{tab:admin_exposure_horserace} \\
Ireland (IRL) & First-choice apps & Public (100\% national portal); coarse narrow fields (32\%) & No (pooled) & Fig.~\ref{fig:admin_reallocation_dynamic}A ('26) \\
Japan (JPN) & Total apps & All univs.\ (broad) / public univs.\ (occ.\ \& '26, fixed panel) & No (pooled) & Figs.~\ref{fig:admin_reallocation_dynamic}, \ref{fig:admin_aei_dynamic_did} ('26); Tabs.~\ref{tab:admin_exposure_horserace}, \ref{tab:app_admin_demographics} \\
Mexico (MEX) & Total apps & Public \& private (81\% entrants, excl.\ flagship); in-person, fixed panel & No (pooled) & Figs.~\ref{fig:admin_reallocation_dynamic}, \ref{fig:admin_aei_dynamic_did}; Tabs.~\ref{tab:admin_exposure_horserace}, \ref{tab:app_admin_demographics} \\
Norway (NOR) & First-choice apps & Public \& private (27 institutions); Norwegian-taught in-person & Mostly (Nor.-lang.) & Figs.~\ref{fig:admin_reallocation_dynamic} ('26), \ref{fig:admin_aei_dynamic_did} ('26); Tab.~\ref{tab:admin_exposure_horserace} \\
Portugal (PRT) & First-choice apps & Public in-person (all 30 public univs., $\sim$72\% seats); fixed panel & Yes (non-EU excl.) & Figs.~\ref{fig:admin_reallocation_dynamic} ('26), \ref{fig:admin_aei_dynamic_did} ('26); Tab.~\ref{tab:admin_exposure_horserace} \\
El Salvador (SLV) & First-choice apps & Sole public university (100\% public); in-person, fixed panel & No ($<1\%$ foreign) & Figs.~\ref{fig:admin_reallocation_dynamic} ('26), \ref{fig:admin_aei_dynamic_did} ('26); Tab.~\ref{tab:admin_exposure_horserace} \\
Slovenia (SVN) & First-choice apps & Public \& state-funded (100\% in-person); fixed panel & Yes (non-EU excl.) & Figs.~\ref{fig:admin_reallocation_dynamic} ('26), \ref{fig:admin_aei_dynamic_did} ('26); Tab.~\ref{tab:admin_exposure_horserace} \\
Sweden (SWE) & First-choice apps & Public \& private (88\% of 1st choices); domestic round, fixed panel & Mostly (int'l excl.) & Figs.~\ref{fig:admin_reallocation_dynamic} ('26), \ref{fig:admin_aei_dynamic_did} ('26); Tabs.~\ref{tab:admin_exposure_horserace}, \ref{tab:app_admin_demographics} \\
\midrule
\multicolumn{5}{l}{\textit{Panel B: Complete Balanced 59-Country PISA Panel (2015--2025, Grouped by Continent)}} \\
\multicolumn{5}{p{\dimexpr\textwidth-2\tabcolsep\relax}}{%
\textbf{Europe (33):} AUT, BGR, CHE, CZE, DEU, DNK, ESP, EST, FIN, FRA, GBR, GEO, GRC, HRV, HUN, IRL, ISL, ITA, KSV, LTU, LVA, MDA, MKD, MLT, MNE, NLD, NOR, POL, PRT, ROU, SVK, SVN, SWE. \quad
\textbf{North \& Central America (5):} CAN, CRI$^*$, DOM, MEX, USA. \quad
\textbf{South America (5):} BRA, CHL, COL, PER, URY. \quad
\textbf{Asia (14):} ARE, HKG, IDN, ISR, JOR, JPN, KOR, MAC, QAT, SGP, TAP, THA, TUR, VNM. \quad
\textbf{Oceania (2):} AUS, NZL.} \\
\bottomrule
\end{tabularx}
\vspace{0.5ex}
\begin{minipage}{\textwidth}
\scriptsize
\textit{Notes:} In Panel~A, all 20 audited application countries also enter the extensive-margin check in Figure~\ref{fig:app_extensive_margin_admin_vs_pisa}. ``In-person'' indicates that online and distance-learning degrees are excluded; ``fixed panel'' indicates that the same set of universities or degree programs is held constant over time so portal expansions do not distort field shares. In the ``Domestic Only?'' column, ``Yes'' denotes portals that restrict directly to domestic (or EU/local) applicants; ``Mostly'' denotes portals where nationality is unobserved in raw tables, but international rounds, English-taught tracks, or non-resident fee categories are excluded by construction; and ``No (pooled)'' denotes portals that report domestic and international applicants together. In Panel~B, $^*$ marks Costa Rica, which is omitted from socioeconomic analyses due to missing 2022 and 2025 socioeconomic indices ($G=58$).
\end{minipage}
\end{table}

\section{Field-of-Study Harmonization and ISCO-08 Crosswalk}
\label{app:crosswalk}

\begin{figure}[htbp]
\centering
\includegraphics[width=\textwidth]{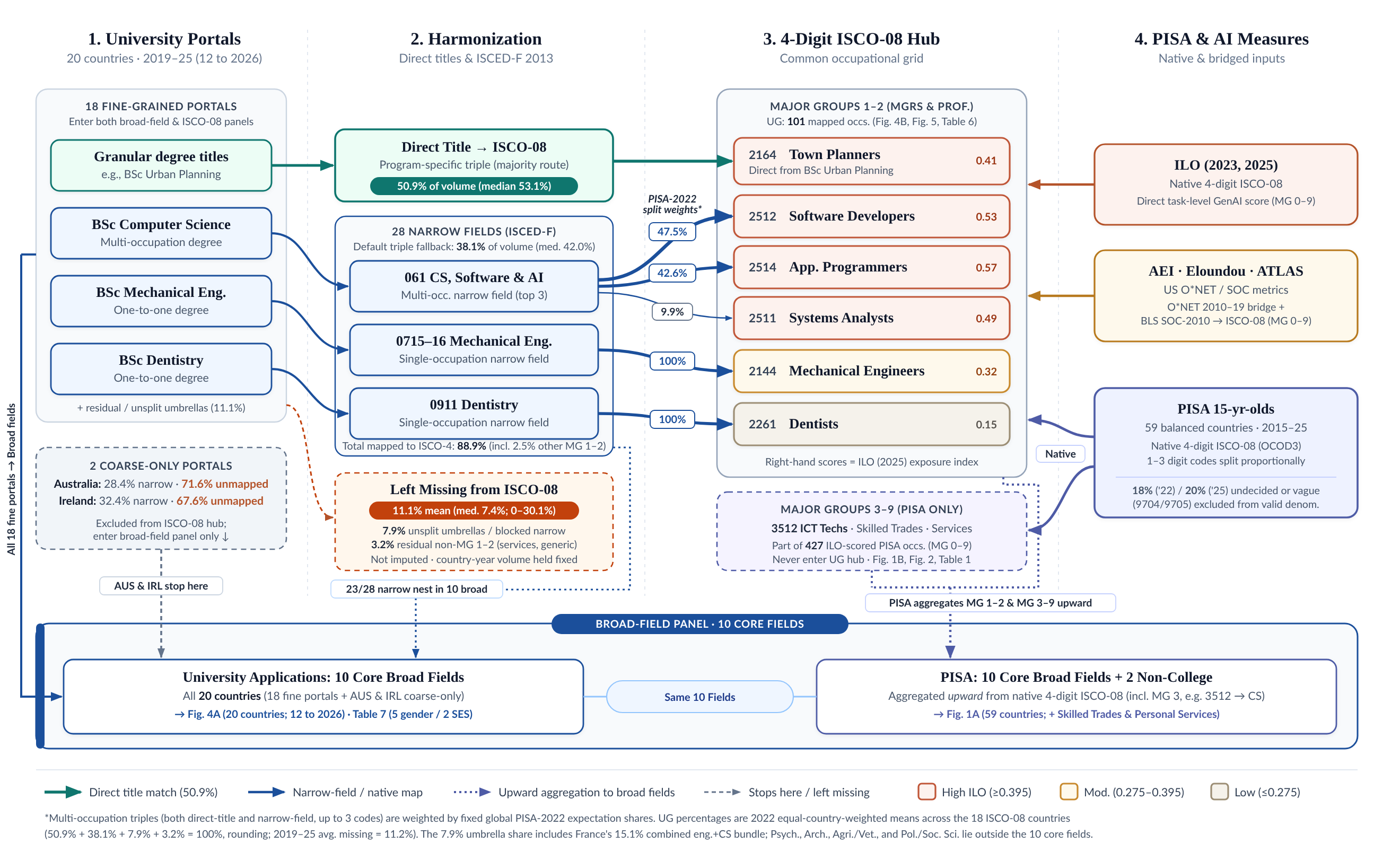}
\caption[Data harmonization and ISCO-08 crosswalk architecture]{\textbf{Data harmonization and four-digit ISCO-08 crosswalk architecture.}
University applications across 18 fine-grained portals map into four-digit ISCO-08 Major Groups~1--2 (101 distinct occupations, 2019--2025) either directly via program-specific titles when ISCED-F do not exist or via 28 harmonized ISCED-F~2013 narrow-field defaults. Multi-occupation triples are split using fixed global PISA-2022 expectation shares. OECD PISA enters natively at four-digit ISCO-08 (427 ILO-scored occupations across Major Groups~0--9 after proportional reallocation of truncated one- to three-digit codes), alongside native ILO \citep{gmyrek2023generative, gmyrek2025generative} and SOC-bridged \citep{handa2025economic, eloundou2024gpts, iscenko2026googlesaieconomy} AI measures. Occupation boxes are shaded and labeled by ILO (2025) exposure tier. In the bottom broad-field panel, all 20 university portals (including Australia and Ireland, which stop here) map into 10 core fields, while PISA aggregates native four-digit ISCO-08 codes upward adding two non-college groups.}
\label{fig:app_crosswalk_schematic}
\end{figure}

To compare teenagers' career expectations, undergraduate degree applications, and external AI exposure measures we need to map degrees and AI exposure measures to occupations. In all occupation-level analyses, we use four-digit ISCO-08 codes as the occupation categories and we harmonize broad-field comparisons to 10 degree fields. Figure~\ref{fig:app_crosswalk_schematic} summarizes the full mapping pipeline, but we detail each step below.

\begin{figure}[htbp]
\centering
\includegraphics[width=\textwidth]{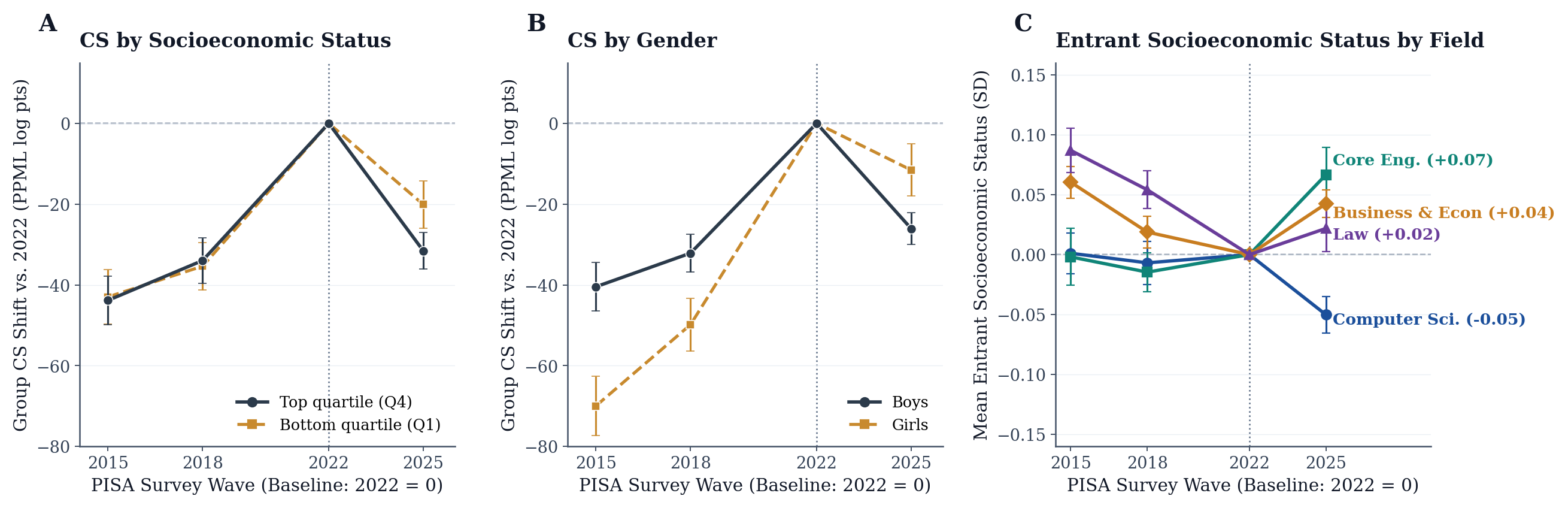}
\caption[Four-wave temporal trajectories of socio-demographic moderators in PISA (2015--2025)]{\textbf{Four-wave temporal trajectories of socio-demographic moderators in PISA (2015--2025, indexed to 2022 $= 0$).} Equal-country-weighted trajectories across the balanced 59-country PISA panel with $\pm 1$ jackknife standard error bars (vertical dotted line marks 2022). \textit{Panels~A and~B} plot group-specific Computer Science shifts (PPML log points relative to 2022) by socioeconomic status (top versus bottom \texttt{ESCS} quartile across 58 countries) and by gender (boys versus girls across all 59 balanced countries). \textit{Panel~C} tracks mean within-country entrant socioeconomic status (standard deviations relative to 2022) across Computer Science, Core Engineering, Business and Economics, and Law. Socioeconomic sorting out of Computer Science exhibits flat 2015--2022 pre-trends before diverging sharply after 2022, whereas the gender gap continues a pre-existing narrowing trend.}
\label{fig:app_pisa_demog_temporal}
\end{figure}

\paragraph{PISA Career Expectations (Native ISCO-08 and Broad-Field Aggregation).}
In OECD PISA, 15-year-olds' expected occupations are coded directly into four-digit ISCO-08 codes.\footnote{
Valid truncated one- to three-digit ISCO-08 codes are proportionally reallocated to their four-digit child occupations using each country-wave's four-digit level distribution, falling back to the equal country and same wave distribution when a country-wave has no four-digit children for that prefix. For example, a truncated three-digit response coded as \texttt{251} (Software and Applications Developers and Analysts) is split proportionally across its four-digit children (\texttt{2511} Systems Analysts, \texttt{2512} Software Developers, \texttt{2513} Web and Multimedia Developers, and \texttt{2514} Applications Programmers) according to that country-wave's exact four-digit shares, if there are other responses coded to the lower-level children. Countries that masked all 2025 responses to two digits (Belgium, El Salvador, and Luxembourg) are excluded from the balanced panel.
} All occupation-level PISA exhibits (Figure~\ref{fig:pisa_headline}b, Figure~\ref{fig:pisa_ilo_scatter}, Table~\ref{tab:pisa_exposure_horserace}) therefore use these native four-digit ISCO-08 codes directly, with no degree crosswalk required. Only for broad-field comparisons alongside university applications (Figure~\ref{fig:pisa_headline}a, Figure~\ref{fig:pisa_cs_moderators}, and~\ref{fig:app_pisa_demog_temporal}) do we aggregate native ISCO-08 codes into the 10 core university fields plus non-college occupational groups. This is not the same mapping as Table~\ref{tab:app_crosswalk}, which maps from degrees to the same core fields and finally to ISCO codes, which we detail below. The reason is that Table~\ref{tab:app_crosswalk} maps from degrees outward to ISCO codes, whereas PISA maps from ISCO codes which include non-college occupational groups into the same 10 broad fields.

\paragraph{University Applications: ISCED-F 2013 Harmonization and ISCO-08 Mapping.}
Since national admissions data sources report degrees or fields of study rather than occupations, we construct a harmonization anchored to UNESCO's ISCED-F 2013 classification in two steps (Table~\ref{tab:app_crosswalk}):
\begin{enumerate}[leftmargin=1.4em, itemsep=0.25em]
\item \textit{Broad-field panel (20 countries; Figure~\ref{fig:admin_reallocation_dynamic}a and demographic exhibits).} Across all 20 balanced university application countries (12 extending through 2026), we group programs into 10 broad fields of study (Table~\ref{tab:app_crosswalk}, Panel~A). Whenever a country reports only an high level category spanning multiple fields (for example, Australia's broad ASCED categories combining creative arts with communications or humanities with law), we leave the affected broad fields missing rather than imputing a split, while holding total country-year application volume fixed. These broad-field comparisons (Figure~\ref{fig:admin_reallocation_dynamic}a, Appendix Table~\ref{tab:app_admin_demographics}) do not rely on any ISCO-08 occupational crosswalk.
\item \textit{Occupation-level panel (18 countries; Figure~\ref{fig:admin_reallocation_dynamic}b, Figure~\ref{fig:admin_aei_dynamic_did}, and Appendix Table~\ref{tab:admin_exposure_horserace}).} On the 18 countries with granular program reporting (12 extending through 2026), we classify programs into 28 mutually exclusive narrow ISCED-F 2013 fields (expanding the 10 core fields with psychology, architecture, agriculture and veterinary medicine, and social sciences; Table~\ref{tab:app_crosswalk}) and map them to four-digit ISCO-08 target occupations. We exclude Australia and Ireland because their coarse registries map only 28\% and 32\% of 2022 application volume cleanly to narrow fields, whereas all 18 included systems map at least 69\% (ranging from 69\% to 99\%). Unsplit narrow categories (such as three-digit ISCED-F 031 combining economics and psychology, or 073 combining architecture and civil engineering) are left missing rather than imputed. Every program is mapped to its primary and up to three main target four-digit ISCO-08 occupations, strictly restricted to managerial and professional jobs (ISCO-08 Major Groups 1 and 2, codes 1000--2999) so associate-professional and technician codes are removed. Where national portals publish finer degree titles, programs are mapped directly to program-specific Major Group 1--2 ISCO-08 codes (yielding 101 distinct four-digit occupations across the 18 countries, 49--85 per country in 2022), falling back to the narrow field's canonical Table~\ref{tab:app_crosswalk} mapping where finer program detail is unavailable.
\end{enumerate}

\paragraph{Allocating Multi-Occupation Degrees Across ISCO-08 Codes.}
Some university degrees correspond one-to-one to a single four-digit ISCO-08 occupation (for example, Dentistry to code 2261 or Veterinary Medicine to 2250), whereas others prepare graduates for two or three closely related occupations. Strictly when constructing the 18-country four-digit ISCO-08 university application panel used in Figure~\ref{fig:admin_reallocation_dynamic}b, Figure~\ref{fig:admin_aei_dynamic_did}, and Appendix Table~\ref{tab:admin_exposure_horserace}, we allocate each multi-occupation degree's application volume across its target occupations in proportion to those occupations' fixed global PISA-2022 career-expectation shares.\footnote{For example, Computer Science degrees map to three ISCO-08 occupations: Software Developers (2512), Applications Programmers (2514), and Systems Analysts (2511). Under global PISA-2022 weights, Computer Science applications are split 47.5\%, 42.6\%, and 9.9\% across these three occupations, respectively (compared with 100\% to 2512 under primary-occupation weighting, or 33.3\% each under equal weighting).} Holding these split weights fixed at their 2022 global values preserves total application volume without double-counting and ensures that post-2022 occupation-level changes reflect administrative application shifts rather than time-varying weights. We also construct primary occupation only (100\% to the primary code) and equal-weight top-three alternatives to verify robustness to this allocation rule. This weighting step applies only to the occupation-level university application panel and does not affect broad-field university analyses or any PISA exhibit.

\paragraph{AI Exposure Estimates and AI Usage Metrics.}
Finally, the external AI exposure measures are aligned to the same four-digit ISCO-08 grid. The ILO generative AI indexes \citep{gmyrek2023generative, gmyrek2025generative} are natively coded in four-digit ISCO-08. The Anthropic Economic Index \citep{handa2025economic}, \citet{eloundou2024gpts}, and Google ATLAS \citep{iscenko2026googlesaieconomy} are bridged from US O*NET and Standard Occupational Classification (SOC) occupational metrics to four-digit ISCO-08 using the official US Bureau of Labor Statistics SOC-2010 to ISCO-08 crosswalk and the O*NET 2010-to-2019 SOC bridge (without imputing suppressed ATLAS occupation groups).

\begin{table}[htbp]
\centering
\scriptsize
\setlength{\tabcolsep}{4.0pt}
\caption{Canonical Harmonization of University Fields of Study to ISCED-F 2013 and Four-Digit ISCO-08 Occupations}
\label{tab:app_crosswalk}
\begin{tabularx}{\textwidth}{p{2.5cm}Xp{2.3cm}cp{2.2cm}}
\toprule
\textbf{Broad Field} & \textbf{Narrow Field of Study (28)} & \textbf{ISCED-F 2013} & \textbf{Primary ISCO-08} & \textbf{Additional Top-3 ISCO-08} \\
\midrule
\multicolumn{5}{l}{\textit{Panel A: 10 Core Broad Fields (All 20 Balanced University Systems)}} \\
Computer Science & Computer Science, Software, AI \& IT & 0611--0619 & 2512 & 2514, 2511 \\
Core Engineering & Electrical, Electronics \& Telecom Eng. & 0713--0714 & 2151 & 2152, 2153 \\
 & Mechanical, Automotive \& Aerospace Eng. & 0715--0716 & 2144 & --- \\
 & Civil, Construction \& Environmental Eng. & 0732, 0712 & 2142 & 2143, 2165 \\
 & Chemical, Industrial \& Materials Eng. & 0711, 0721--0724 & 2141 & 2145, 2146 \\
Natural Sciences \& Math & Biological \& Environmental Sciences & 0511--0522 & 2131 & 2133 \\
 & Physics, Chemistry \& Earth Sciences & 0531--0533 & 2111 & 2113, 2114 \\
 & Mathematics, Actuarial \& Statistics & 0541--0542 & 2120 & --- \\
Languages \& Humanities & Languages, Literature \& Translation & 0231--0232 & 2643 & --- \\
 & History, Philosophy \& Theology & 0221--0223 & 2633 & 2636 \\
Communications \& Media & Journalism, Media \& Public Relations & 0321, 0211 (media) & 2642 & 2641, 2432 \\
Creative Arts \& Design & Graphic, Industrial \& Visual Design & 0212--0214 & 2166 & 2163, 2651 \\
 & Music, Drama \& Film/Performing Arts & 0215, 0211 (film) & 2652 & 2655, 2654 \\
Business \& Economics & Accounting, Banking \& Finance & 0411--0412 & 2411 & 2412, 2413 \\
 & Business Administration \& Marketing & 0413--0417 & 2421 & 2431, 1221 \\
 & Economics \& Econometrics & 0311 & 2631 & 2413, 2421 \\
Law & Law \& Legal Studies & 0421 & 2611 & 2612, 2619 \\
Health \& Medicine & Medicine & 0912 & 2211 & 2212 \\
 & Dentistry & 0911 & 2261 & --- \\
 & Nursing \& Midwifery & 0913 & 2221 & 2222 \\
 & Pharmacy & 0916 & 2262 & --- \\
 & Physiotherapy, Nutrition \& Allied Health & 0914--0915, 0917 & 2264 & 2265, 2266 \\
Education & Education \& Teacher Training & 0111--0114 & 2330 & 2341, 2342 \\
\midrule
\multicolumn{5}{l}{\textit{Panel B: Extended Broad Fields (13-Field Taxonomy) and Narrow Social Science Carve-Out}} \\
Psychology & Psychology \& Behavioral Sciences & 0313 & 2634 & --- \\
Architecture & Architecture \& Urban Planning & 0731 & 2161 & 2162, 2164 \\
Agriculture \& Vet. & Veterinary Medicine & 0841 & 2250 & --- \\
 & Agriculture, Forestry \& Food Science & 081--083, 0721 (food) & 2132 & --- \\
Social Sciences (Narrow) & Political Science, Sociology \& Anthropology & 0312, 0314 & 2632 & 2422, 2633 \\
\bottomrule
\end{tabularx}
\vspace{0.5ex}
\begin{minipage}{\textwidth}
\scriptsize
\textit{Notes:} Table reports the post-audit canonical mapping from harmonized university fields of study to UNESCO ISCED-F 2013 codes and four-digit ISCO-08 occupations (strictly restricted to Major Groups 1 and 2, codes 1000--2999). Computer Engineering programs classified under ISCED-F 0714 are routed to Computer Science where degree titles permit; generic programs, social work (092), and personal/transport services (10) remain in the residual category. Unsplit coarse umbrellas (e.g., three-digit ISCED-F 031 or 073) are set to missing in narrow and occupation-level regressions rather than imputed.
\end{minipage}
\end{table}

\section{Domestic ICT Hiring and Computer Science Exits}
\label{app:ict_hiring}

To examine whether post-2022 exits from Computer Science are confined to countries experiencing domestic technology hiring freezes, we link our four-digit PISA panel and national public university administrative records to two public Eurostat labor-market series: annual ICT specialist employment by age group (ages 15--34 vs.\ 35--74, adjusted for overall workforce aging) and quarterly Information and Communication (NACE, Section~J) job vacancies. Across all 29 European PISA countries covered by Eurostat, Computer Science career expectation shifts correlate positively and significantly with the demographically adjusted young-minus-older ICT employment gap ($\rho= +0.46$; Spearman $\rho = +0.49$), confirming that local entry-level hiring compression amplifies exits. Yet the OLS intercept at zero age gap remains sharply negative, meaning that where gaps are absent or moderately positive we still witness a shift away from Computer Science career expectations. Table~\ref{tab:app_ict_hiring_robustness} lists every European PISA country (with at least 15{,}000 young ICT specialists in 2022) where young ICT employment expanded by at least 10\% between 2022 and 2025. Nine of the ten countries still experienced declining 15-year-old Computer Science expectations, and among those with national public university demand or cutoff records, applications or admission cutoffs also fell in every system except France.

\begin{table}[htbp]
\centering
\scriptsize
\setlength{\tabcolsep}{3.0pt}
\caption{Computer Science Exits in European countries with Expanding Young (15--34) ICT Employment (2022--2025, Public Data Only)}
\label{tab:app_ict_hiring_robustness}
\resizebox{\textwidth}{!}{%
\begin{tabular}{lccccc}
\toprule
& \textbf{Young (15--34) ICT} & \textbf{ICT Vacancies} & \textbf{PISA CS Share} & \textbf{Public Univ.\ CS} & \textbf{National CS Cutoff} \\
\textbf{Country} & \textbf{Emp.\ (2022$\to$25)} & \textbf{(2025 vs.\ 2019)} & \textbf{(2022$\to$25)} & \textbf{Apps.\ (2022$\to$25)} & \textbf{(CS $-$ Eng., SD)} \\
\midrule
Portugal  & $+30.3\%$ & $+114.2\%$ & $-11.1\%$ & $-23.6\%$ & $-1.8$ (22$\to$25) \\
Spain     & $+28.9\%$ & $+51.5\%$  & $-37.9\%$ & $+6.1\%$ (peaked '23) & $-2.1$ (22$\to$25) \\
Croatia   & $+22.5\%$ & $-30.4\%$  & $-19.1\%$ & Quota-rationed & $-1.7$ (23$\to$25) \\
Bulgaria  & $+22.0\%$ & $+45.0\%$  & $-43.4\%$ & --- & --- \\
France    & $+21.4\%$ & $-18.4\%$  & $-15.4\%$ & $+14.0\%$ & $+2.1$ (22$\to$25) \\
Lithuania & $+21.0\%$ & $+50.4\%$  & $-41.9\%$ & $-18.1\%$ ($-38.0\%$ by '26) & --- \\
Serbia    & $+18.0\%$ & ---        & $-33.8\%$ & --- & --- \\
Poland    & $+15.8\%$ & $-31.2\%$  & $-33.1\%$ & Quota-rationed & --- \\
Czechia   & $+12.2\%$ & $-75.8\%$  & $-18.8\%$ & $-24.6\%$ ($-36.1\%$ by '26) & --- \\
Austria   & $+12.0\%$ & ---        & $+1.5\%$  & Quota-rationed & --- \\
\bottomrule
\end{tabular}%
}
\vspace{0.5ex}
\begin{minipage}{\textwidth}
\scriptsize
\textit{Notes:} Table includes all European countries in the four-digit PISA 2022--2025 sample with at least 15{,}000 young (ages 15--34) ICT specialists in 2022 whose young ICT employment grew by at least $+10\%$ over 2022--2025 (Belgium is excluded because PISA 2025 reported only two-digit occupation codes). Column~(1) reports percentage growth in ICT specialists aged 15--34 from Eurostat \texttt{isoc\_sks\_itspa}; Column~(2) reports net percentage change in annual mean NACE Section~J (Information and Communication) job vacancies between 2019 and 2025 from Eurostat \texttt{jvs\_q\_nace2} (total country scope); Column~(3) reports the relative percentage change in 15-year-old PISA Computer Science career expectation shares; Column~(4) reports relative percentage changes in Computer Science application shares from national public unrationed portals (Portugal DGES CNA, Spain SIIU, France MESR Parcoursup balanced panel, Lithuania LAMA BPO, and Czechia M\v{S}MT, with 2022--2026 changes in parentheses where available); and Column~(5) reports national multi-university market-clearing admission cutoff shifts for Computer Science minus Core Engineering in pre-shock standard deviations (Portugal DGES CNA, Spain SIIU, Croatia AZVO/NISpVU, and France MESR Parcoursup; single-university cutoffs such as Politechnika Pozna\'nska in Poland, $-1.0$~SD over 2022--2026, are omitted). All series are drawn strictly from public statistical and administrative registries.
\end{minipage}
\end{table}

\section{Extensive Margin: Cohort-Adjusted University Participation and PISA College Intentions}
\label{app:cohort_participation}

Because our administrative regressions track field shares with country fixed effects, a uniform change in university participation across fields is absorbed by the fixed effects, whereas exit concentrated among prospective students of AI-exposed fields could make skipping higher education appear as field reallocation. To test for exit on the extensive margin, we run checks in both PISA and undergraduate application data.

\begin{figure}[htbp]
\centering
\includegraphics[width=\textwidth]{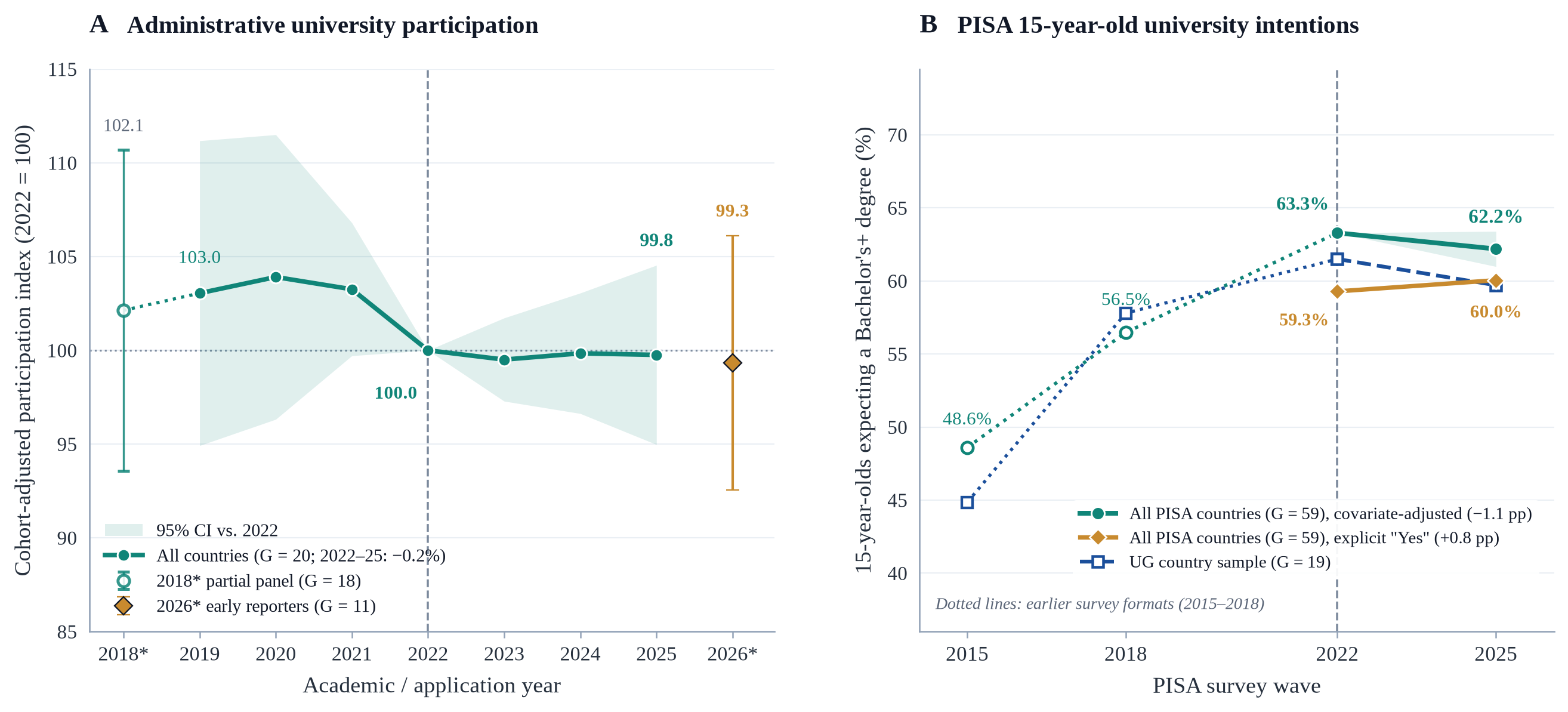}
\caption[Extensive margin: university participation and PISA college intentions]{\textbf{Extensive margin: university participation and PISA college intentions (2015--2026).}
\textit{Panel~A} shows the equal-country-weighted mean cohort-adjusted university participation index ($2022 = 100$) across all 20 application countries, extended to 2018 and 2026 for available countries (with 95\% confidence bands relative to 2022).
\textit{Panel~B} shows the equal-country-weighted share of 15-year-olds in PISA expecting a Bachelor's degree or higher across all four waves. Dotted lines before 2022 mark earlier survey formats; solid lines over 2022--2025 use the identical questionnaire under covariate-adjusted imputation (assigning undecided and missing responses from test scores, socioeconomic status, and gender) and explicit ``Yes'' definitions.}
\label{fig:app_extensive_margin_admin_vs_pisa}
\end{figure}

First, we measure aggregate university participation across all application sample by dividing each country's total domestic applicants (or first-year entrants) by its 18-to-19-year-old population, using registered counts from Eurostat for 12 European countries, ONS/UCAS age-18 estimates for the United Kingdom, and UN World Population Prospects 2024 for the remaining 7 countries. As shown in Figure~\ref{fig:app_extensive_margin_admin_vs_pisa}A, cohort-adjusted participation remains flat after 2022 across the full sample as well as in early-reporting 2026 registries.

Second, we examine the share of 15-year-olds in PISA expecting to complete a Bachelor's degree or higher (Figure~\ref{fig:app_extensive_margin_admin_vs_pisa}B). Between 2022 and 2025, when the survey used an identical question format, undecided (``I don't know'') responses fell sharply among lower-scoring students who otherwise tend to report no intention of getting a college degree. To account for this level shift in response rates to the question, we display both the unadjusted ``Yes'' answers to expectations of going into college or further, and an alternative measure that imputes the earlier ``I don't know'' answers according to demographics. With both metrics, we observe no significant decrease in students intentions of going into college.

\section{Supplementary Figures and Tables}
\label{app:exposure_tables}
\label{app:admin_demographics}

\input{tab_admin_exposure_horserace}

\begin{table}[htbp]
\centering
\footnotesize
\setlength{\tabcolsep}{4.0pt}
\caption{Socioeconomic and Gender Gaps in Computer Science University Applications (2019--2025, Log Points)}
\label{tab:app_admin_demographics}
\begin{tabularx}{\textwidth}{lXcccc}
\toprule
\textbf{country} & \textbf{Subgroup Contrast (Portal)} & \textbf{2019--2022} & \textbf{2022--2025} & \textbf{DiD} & \textbf{Slope Break (/yr)} \\
\midrule
\multicolumn{6}{l}{\textit{Panel A: Socioeconomic Status Proxies (Higher minus Lower Socioeconomic Status)}} \\
United Kingdom & POLAR4 Q5 vs.\ Q1 (UCAS) & $+10.9$ & $-17.7$ & $-28.6$ & $-10.5^{***}$ (2.1) \\
France & Non-aid vs.\ aid (Parcoursup) & $-13.7$ & $-18.5$ & $-4.8$ & $-1.1$ (0.7) \\
\midrule
\multicolumn{6}{l}{\textit{Panel B: Gender (Men minus Women)}} \\
Sweden & First-choice applications (UHR) & $-2.7$ & $-29.8$ & $-27.0$ & \\
France & Total applications (Parcoursup) & $-7.9$ & $-25.8$ & $-17.9$ & \\
United Kingdom & UK-domiciled applications (UCAS) & $-13.7$ & $-21.8$ & $-8.1$ & \\
Japan (public) & Balanced Pure-CS depts.\ (NIAD-QE) & $-6.9$ & $-10.5$ & $-3.6$ & \\
Mexico & Balanced institutions (ANUIES) & $+5.1$ & $-8.5$ & $-13.6$ & \\
\cmidrule(lr){1-6}
\textbf{Mean (5 portals)} & Equal-weighted average (SE) & $-5.2$ (3.1) & $-19.3^{**}$ (4.2) & $-14.0^{**}$ (4.1) & \\
\bottomrule
\end{tabularx}
\vspace{0.5ex}
\begin{minipage}{\textwidth}
\scriptsize
\textit{Notes:} Entries report within-group changes in log Computer Science application shares ($100 \times \Delta \ln s$) across balanced 2019--2025 university application portals, expressed as higher minus lower socioeconomic status in Panel~A and men minus women in Panel~B. Difference-in-differences (DiD) equals the 2022--2025 change minus the 2019--2022 change. In Panel~A, the two proxies measure distinct constructs (neighborhood higher-education participation quintiles in the United Kingdom and means-tested financial aid in France) and are therefore reported separately rather than pooled; annual slope breaks come from country-specific piecewise-linear regressions $y_t = \alpha + \beta(t - 2022) + \gamma\max(0, t - 2022) + \varepsilon_t$ over 2019--2025 with OLS standard errors in parentheses. In Panel~B, standard errors and significance stars on the 5-portal mean reflect two-sided $t$-tests across the five countries ($G = 5$, $\text{df} = 4$). $^{***} p < 0.01$, $^{**} p < 0.05$, $^{*} p < 0.10$.
\end{minipage}
\end{table}

\begin{figure}[htbp]
\centering
\includegraphics[width=\textwidth]{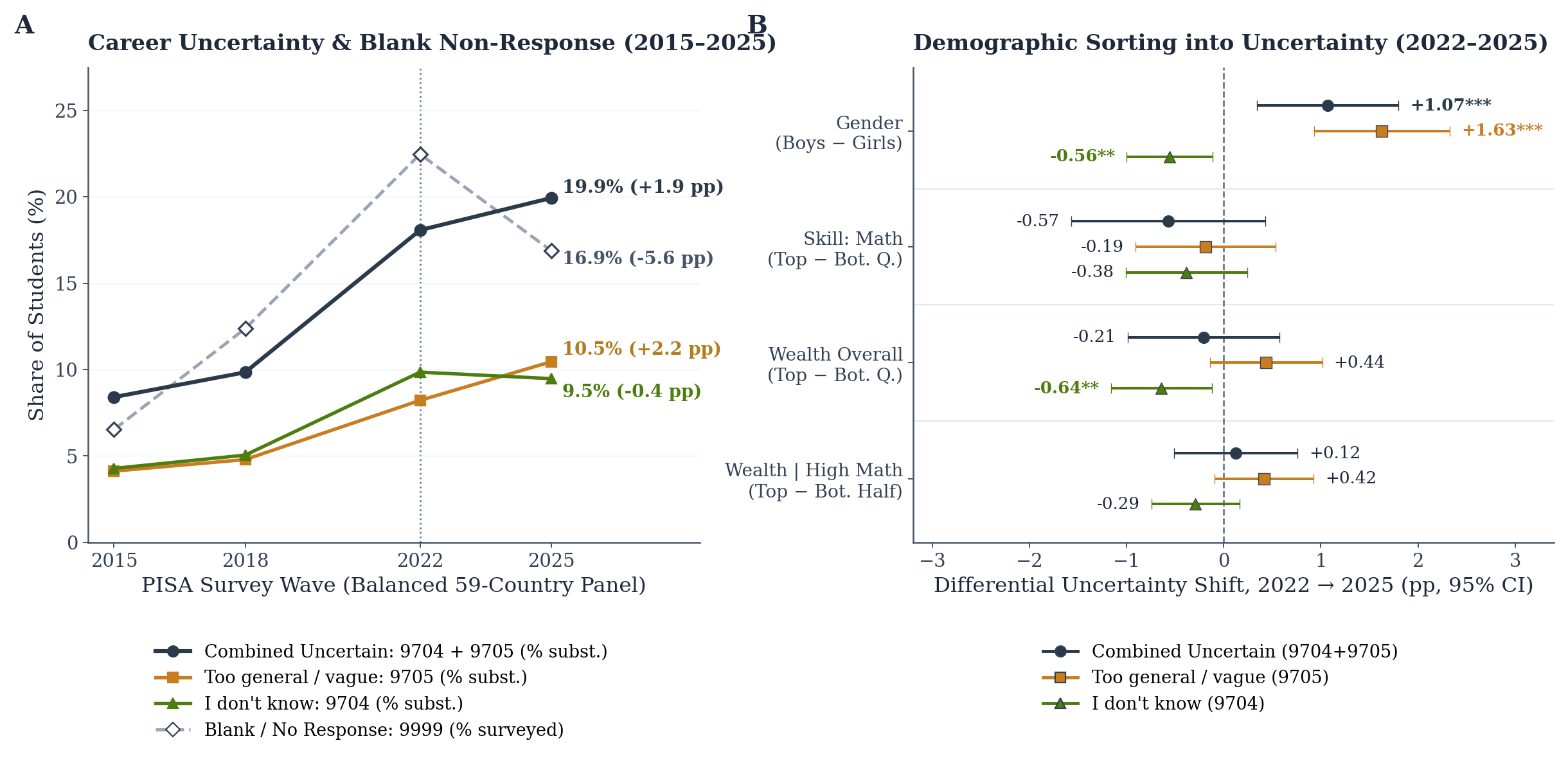}
\caption[PISA career uncertainty trends and demographic sorting (2015--2025)]{\textbf{PISA career uncertainty and demographic sorting into uncertain responses (2015--2025).} \textit{Panel~A} tracks equal-country-weighted four-wave shares across the balanced 59-country panel for combined career uncertainty (indigo circles, ISCO codes 9704 and 9705 as a share of substantive responses), vague replies (amber squares, code 9705), explicit ``I don't know'' answers (teal triangles, code 9704), and blank non-response (dashed grey line with hollow diamonds, code 9999 as a share of all surveyed students). \textit{Panel~B} plots 2022--2025 differential shifts in these three uncertainty measures (percentage points, 95\% confidence intervals) by gender (boys minus girls across all 59 countries), math score (top minus bottom quartile, 59 countries), overall socioeconomic status (top minus bottom quartile, 58 countries), and socioeconomic status among top-half math scorers (58 countries). Career uncertainty rose primarily during the COVID-19 pandemic and moved evenly across socioeconomic groups among higher-scoring students, while vague replies rose slightly more among boys. $^{***} p < 0.01$, $^{**} p < 0.05$, $^{*} p < 0.10$.}
\label{fig:app_pisa_uncertainty}
\end{figure}

\end{document}

%% file: tab_pisa_exposure_horserace.tex
\begin{table}[htbp]
\centering
\footnotesize
\setlength{\tabcolsep}{5pt}
\caption{Within-Country Four-Digit ISCO-08 Exposure Regressions (All-59, \% Shift per SD)}
\label{tab:pisa_exposure_horserace}
\begin{tabular}{lcccc}
\toprule
\textbf{AI Exposure Measure (1 SD)} & \textbf{2022--25 shift} & \textbf{SE} & \textbf{$p$-value} & \textbf{2018--22 placebo} \\
\midrule
Anthropic AEI auto.\ breadth                 & $-8.96\%^{***}$ & (1.80) & 0.004 & $+1.86\%$ (0.667) \\
Eloundou et al.\ (2024) GPT-4 $\beta$        & $-8.20\%^{***}$ & (1.62) & 0.001 & $+1.39\%$ (0.870) \\
ILO (2025) mean exposure                     & $-7.30\%^{**}$ & (2.24) & 0.019 & $+2.22\%$ (0.579) \\
ILO (2023) mean exposure                     & $-6.11\%^{**}$ & (2.21) & 0.036 & $+1.14\%$ (0.515) \\
Google ATLAS intensive use                   & $-5.89\%^{**}$ & (2.27) & 0.030 & $+3.22\%$ (0.327) \\
Google ATLAS auto.\ proxy (L3 $\times$ L1)   & $-5.85\%^{**}$ & (2.61) & 0.041 & $+2.47\%$ (0.838) \\
\bottomrule
\end{tabular}
\vspace{0.5ex}
\parbox{\textwidth}{\scriptsize \textit{Notes:} Country-fixed-effects weighted least squares regressions of symmetric Davis--Haltiwanger percentage shifts on standardized four-digit ISCO-08 AI exposure across the balanced 59-country PISA panel (equal country weights; baseline 2022 share-weighted SD). Scored occupations: 419 (AEI), 423 (Eloundou, ILO 2025, ILO 2023), 406 (ATLAS intensive use), and 402 (ATLAS auto.\ proxy). Parentheses report two-digit ISCO-08 clustered standard errors in the SE column and two-sided wild cluster bootstrap $p$-values in the 2018--22 placebo column. Pre-AI placebos are scaled to a three-year equivalent. The ATLAS auto.\ proxy multiplies broad-SOC (L3) intensive use by major-SOC (L1) end-to-end automation share, which Google ATLAS v1.0 reports only at the L1 level. $^{***} p < 0.01$, $^{**} p < 0.05$, $^{*} p < 0.10$.}
\end{table}

%% file: tab_admin_exposure_horserace.tex
\begin{table}[htbp]
\centering
\footnotesize
\setlength{\tabcolsep}{4.5pt}
\caption{Within-Country Four-Digit ISCO-08 Exposure and Usage Regressions in University Applications (Balanced 18-Country Panel, \% Shift per SD)}
\label{tab:admin_exposure_horserace}
\begin{tabular}{lccccc}
\toprule
\textbf{Measure (1 SD)} & \textbf{2022--25 shift} & \textbf{SE} & \textbf{$p$-value} & \textbf{2019--22 placebo} & \textbf{2022--26 ($G=12$)} \\
\midrule
\multicolumn{6}{l}{\textit{Panel A: Observed AI Usage Metrics}} \\
Anthropic AEI auto.\ breadth                  & $-2.48\%^{**}$ & (0.72) & 0.027 & $-0.55\%$ (0.857) & $-5.95\%^{*}$ (0.058) \\
Anthropic AEI aug.\ breadth                   & $-2.33\%^{**}$ & (0.90) & 0.044 & $+2.45\%$ (0.299) & $-5.37\%^{*}$ (0.080) \\
Google ATLAS intensive use                    & $-0.31\%$ & (1.01) & 0.891 & $+0.60\%$ (0.840) & $-3.13\%$ (0.696) \\
Google ATLAS auto.\ proxy (L3 $\times$ L1)    & $-0.90\%$ & (0.93) & 0.940 & $+2.09\%$ (0.809) & $-5.06\%$ (0.861) \\
Google ATLAS non-negligible                   & $+0.27\%$ & (1.17) & 0.848 & $+1.34\%$ (0.614) & $-2.12\%$ (0.908) \\
\midrule
\multicolumn{6}{l}{\textit{Panel B: Capability-Based Exposure Estimates}} \\
Eloundou et al.\ (2023) GPT-4 $\beta$         & $-1.05\%$ & (0.80) & 0.488 & $+1.79\%$ (0.607) & $-4.03\%$ (0.442) \\
ILO (2025) mean exposure                      & $-1.56\%$ & (0.99) & 0.191 & $+0.25\%$ (0.942) & $-3.63\%$ (0.215) \\
ILO (2023) mean exposure                      & $-1.88\%$ & (1.06) & 0.186 & $+0.36\%$ (0.865) & $-3.57\%$ (0.139) \\
\bottomrule
\end{tabular}
\vspace{0.5ex}
\begin{minipage}{\textwidth}
\scriptsize
\textit{Notes:} Mirrors Table~\ref{tab:pisa_exposure_horserace} on undergraduate applications across disjoint university-mapped four-digit ISCO-08 occupations (Major Groups~1 and~2) in the balanced 18-country panel (2019--2025; $n = 1{,}200$--$1{,}237$ country-occupation cells) and the 12-country early-reporting subset through 2026 (Cyprus, Denmark, El Salvador, Finland, Greece, Hong Kong, Hungary, Japan, Norway, Portugal, Slovenia, and Sweden). All columns estimate country-fixed-effects weighted least squares regressions of symmetric Davis--Haltiwanger percentage shifts, $200 \times (s_1 - s_0)/(s_1 + s_0)$, with equal country weights, within-country normalized midpoint occupation weights $0.5(s_0 + s_1)$, and fixed 2022 baseline exposure standard deviations so estimates match Figure~\ref{fig:admin_aei_dynamic_did} exactly. Standard errors are clustered at the two-digit ISCO-08 level (CR1 floored at HC1), with two-sided Webb six-point restricted wild cluster bootstrap $p$-values ($B = 4{,}999$; seed $= 42$) reported in Column~3 and in parentheses for Columns~4 and~5. The Google ATLAS auto.\ proxy multiplies broad-SOC (L3) intensive use by major-SOC (L1) full-automation share without imputing suppressed groups. Clustering the ATLAS auto.\ proxy at the modal major-SOC (L1) group level ($G_{\text{cl}} = 9$) yields 2022--25 SE $= 0.98$ ($p = 0.904$) and 2022--26 SE $= 1.57$ ($p = 0.877$). Annualized trend breaks (2022--25 minus 2019--22, \%/yr per SD, three-wave average weights): $-0.62$ ($p = 0.610$) for AEI automation, $-1.51$ ($p = 0.279$) for AEI augmentation, $-0.31$ ($p = 0.858$) for ATLAS intensive, $-1.01$ ($p = 0.873$) for ATLAS auto.\ proxy, $-0.37$ ($p = 0.803$) for ATLAS non-negligible, $-0.88$ ($p = 0.643$) for Eloundou, $-0.55$ ($p = 0.650$) for ILO 2025, and $-0.72$ ($p = 0.428$) for ILO 2023. $^{***} p < 0.01$, $^{**} p < 0.05$, $^{*} p < 0.10$.
\end{minipage}
\end{table}

%% file: main.bbl
\begin{thebibliography}{80}
\providecommand{\natexlab}[1]{#1}
\providecommand{\url}[1]{\texttt{#1}}
\expandafter\ifx\csname urlstyle\endcsname\relax
  \providecommand{\doi}[1]{doi: #1}\else
  \providecommand{\doi}{doi: \begingroup \urlstyle{rm}\Url}\fi

\bibitem[{Asociaci{\'o}n Nacional de Universidades e Instituciones de
  Educaci{\'o}n Superior (ANUIES)}(2025)]{mex_anuies}
{Asociaci{\'o}n Nacional de Universidades e Instituciones de Educaci{\'o}n
  Superior (ANUIES)}.
\newblock {Anuario Estad{\'i}stico de la Poblaci{\'o}n Escolar en la
  Educaci{\'o}n Superior}.
\newblock ANUIES, Mexico, 2025.
\newblock URL \url{https://anuario.anuies.mx/}.

\bibitem[{Australian Government Department of Education}(2025)]{aus_doe}
{Australian Government Department of Education}.
\newblock {Undergraduate Applications, Offers and Acceptances}.
\newblock Higher Education Statistics, Table A4.1 (2010--2025), 2025.
\newblock URL
  \url{https://www.education.gov.au/higher-education-statistics/undergraduate-applications-offers-and-acceptances-publications}.

\bibitem[Autor and Thompson(2025)]{autor2025expertise}
David Autor and Neil Thompson.
\newblock {Expertise}.
\newblock \emph{Journal of the European Economic Association}, 23\penalty0
  (4):\penalty0 1203--1271, 2025.
\newblock \doi{10.1093/jeea/jvaf023}.
\newblock URL \url{https://doi.org/10.1093/jeea/jvaf023}.

\bibitem[Becker(1964)]{becker1964human}
Gary~S. Becker.
\newblock \emph{{Human Capital: A Theoretical and Empirical Analysis, with
  Special Reference to Education}}.
\newblock National Bureau of Economic Research and Columbia University Press,
  New York, 1964.

\bibitem[Beffy et~al.(2012)Beffy, Foug{\`e}re, and Maurel]{beffy2012choosing}
Magali Beffy, Denis Foug{\`e}re, and Arnaud Maurel.
\newblock {Choosing the Field of Study in Postsecondary Education: Do Expected
  Earnings Matter?}
\newblock \emph{The Review of Economics and Statistics}, 94\penalty0
  (1):\penalty0 334--347, 2012.
\newblock \doi{10.1162/REST_a_00212}.
\newblock URL \url{https://doi.org/10.1162/REST_a_00212}.

\bibitem[Bellaiche et~al.(2023)Bellaiche, Shahi, Turpin, Ragnhildstveit,
  Sprockett, Barr, Christensen, and Seli]{bellaiche2023humans}
Lucas Bellaiche, Rohin Shahi, Martin~Harry Turpin, Anya Ragnhildstveit, Shawn
  Sprockett, Nathaniel Barr, Alexander Christensen, and Paul Seli.
\newblock {Humans versus AI: whether and why we prefer human-created compared
  to AI-created artwork}.
\newblock \emph{Cognitive Research: Principles and Implications}, 8\penalty0
  (1), 2023.
\newblock \doi{10.1186/s41235-023-00499-6}.
\newblock URL \url{https://doi.org/10.1186/s41235-023-00499-6}.

\bibitem[Bick et~al.(2026)Bick, Blandin, and Deming]{bick2026rapid}
Alexander Bick, Adam Blandin, and David~J. Deming.
\newblock {The Rapid Adoption of Generative AI}.
\newblock \emph{Management Science}, 72\penalty0 (10):\penalty0 8440--8456,
  2026.
\newblock \doi{10.1287/mnsc.2025.02523}.
\newblock URL \url{https://doi.org/10.1287/mnsc.2025.02523}.

\bibitem[Bound et~al.(2015)Bound, Braga, Golden, and
  Khanna]{bound2015recruitment}
John Bound, Breno Braga, Joseph~M. Golden, and Gaurav Khanna.
\newblock {Recruitment of Foreigners in the Market for Computer Scientists in
  the United States}.
\newblock \emph{Journal of Labor Economics}, 33\penalty0 (S1):\penalty0
  S187--S223, 2015.
\newblock \doi{10.1086/679020}.
\newblock URL \url{https://doi.org/10.1086/679020}.

\bibitem[Breda and Napp(2019)]{breda2019girls}
Thomas Breda and Clotilde Napp.
\newblock {Girls' comparative advantage in reading can largely explain the
  gender gap in math-related fields}.
\newblock \emph{Proceedings of the National Academy of Sciences}, 116\penalty0
  (31):\penalty0 15435--15440, 2019.
\newblock \doi{10.1073/pnas.1905779116}.
\newblock URL \url{https://doi.org/10.1073/pnas.1905779116}.

\bibitem[Brynjolfsson et~al.(2025)Brynjolfsson, Chandar, and
  Chen]{brynjolfsson2025canaries}
Erik Brynjolfsson, Bharat Chandar, and Ruyu Chen.
\newblock Canaries in the coal mine? six facts about the recent employment
  effects of artificial intelligence.
\newblock Working paper, Stanford Digital Economy Lab, 2025.
\newblock URL
  \url{https://digitaleconomy.stanford.edu/research/canaries-in-the-coal-mine/}.

\bibitem[{Central Applications Office (CAO)}(2025)]{irl_cao_reports}
{Central Applications Office (CAO)}.
\newblock {Board of Directors' Reports Archive}.
\newblock Central Applications Office, Ireland, 2025.
\newblock URL
  \url{https://www.cao.ie/index.php?page=dir_report&bb=aboutCAO&ln=i}.

\bibitem[{Central Applications Office (CAO)}(2026)]{irl_cao_stats}
{Central Applications Office (CAO)}.
\newblock {Media and Statistics: Level 8 First-Preference Application Reports}.
\newblock Central Applications Office, Ireland, 2026.
\newblock URL \url{https://www.cao.ie/index.php?page=mediastats}.

\bibitem[Cepelewicz(2025)]{quanta2025math}
Jordana Cepelewicz.
\newblock {Mathematical Beauty, Truth and Proof in the Age of AI}.
\newblock Quanta Magazine, April 2025.
\newblock Published April 30, 2025.

\bibitem[Chandar and Klein~Teeselink(2026)]{chandar2026how}
Bharat Chandar and Bouke Klein~Teeselink.
\newblock How does {AI} change labor demand? evidence from 41 countries.
\newblock Working Paper SSRN 7498743, Stanford Digital Economy Lab and SSRN,
  2026.
\newblock URL
  \url{https://papers.ssrn.com/sol3/papers.cfm?abstract_id=7498743}.

\bibitem[Codreanu et~al.(2026)Codreanu, Imas, Mateos-Garcia, Emmens, Muiruri,
  Turrell, Jacobs, Kasirzadeh, Trisovic, Chen, Rodchenko, Pollard, Strand,
  Rock, Iscenko, Millet, Thompson, and
  Manyika]{codreanu2026aiscienceearlyinsights}
Mihai Codreanu, Alex Imas, Juan Mateos-Garcia, Joseph Emmens, Evalyne Muiruri,
  Arthur Turrell, Julian Jacobs, Atoosa Kasirzadeh, Ana Trisovic, Yiyuan Chen,
  Tanya Rodchenko, Catherine Pollard, Scott Strand, Daniel Rock, Zanna Iscenko,
  Fabien~Curto Millet, Neil Thompson, and James Manyika.
\newblock Ai in science: Early insights, 2026.
\newblock URL \url{https://arxiv.org/abs/2609.28504}.

\bibitem[Cortes et~al.(2020)Cortes, Jaimovich, Nekarda, and
  Siu]{cortes2020dynamics}
Guido~Matias Cortes, Nir Jaimovich, Christopher~J. Nekarda, and Henry~E. Siu.
\newblock The dynamics of disappearing routine jobs: A flows approach.
\newblock \emph{Labour Economics}, 65:\penalty0 101823, 2020.
\newblock \doi{10.1016/j.labeco.2020.101823}.
\newblock URL \url{https://doi.org/10.1016/j.labeco.2020.101823}.

\bibitem[Davis and Haltiwanger(1992)]{davis1992gross}
Steven~J. Davis and John Haltiwanger.
\newblock Gross job creation, gross job destruction, and employment
  reallocation.
\newblock \emph{The Quarterly Journal of Economics}, 107\penalty0 (3):\penalty0
  819--863, 1992.
\newblock \doi{10.2307/2118365}.

\bibitem[del Rio-Chanona et~al.(2025)del Rio-Chanona, Ernst, Merola, Samaan,
  and Teutloff]{delriochanona_ai_review}
R.~Maria del Rio-Chanona, Ekkehard Ernst, Rossana Merola, Daniel Samaan, and
  Ole Teutloff.
\newblock {AI and jobs. A review of theory, estimates, and evidence}.
\newblock \emph{arXiv preprint arXiv:2509.15265}, 2025.
\newblock \doi{10.48550/arXiv.2509.15265}.
\newblock URL \url{https://arxiv.org/abs/2509.15265}.

\bibitem[{Dire{\c{c}}{\~a}o-Geral do Ensino Superior (DGES)}(2025)]{prt_dges}
{Dire{\c{c}}{\~a}o-Geral do Ensino Superior (DGES)}.
\newblock {Concurso Nacional de Acesso ao Ensino Superior: Estat{\'i}sticas}.
\newblock Government of Portugal, 2025.
\newblock URL \url{https://www.dges.gov.pt/guias/indmain.asp}.

\bibitem[Dodini et~al.(2026)Dodini, Smith, and Xu]{dodini2026degrees}
Samuel Dodini, Tucker Smith, and Yaling Xu.
\newblock {Degrees for GPTs: The Effects of Generative AI on Skill Demand and
  Supply}.
\newblock Working Paper 2642, Federal Reserve Bank of Dallas, 2026.
\newblock URL
  \url{https://www.dallasfed.org/~/media/documents/research/papers/2026/wp2642.pdf}.

\bibitem[Domnisoru and Heikkinen(2026)]{domnisoru2026how}
Ciprian Domnisoru and Tuomas~P. Heikkinen.
\newblock {How is AI Affecting College Major and Course Choices? Evidence from
  Finland}.
\newblock IZA Discussion Paper 19056, IZA Institute of Labor Economics, 2026.
\newblock URL \url{https://docs.iza.org/dp19056.pdf}.

\bibitem[Eloundou et~al.(2024)Eloundou, Manning, Mishkin, and
  Rock]{eloundou2024gpts}
Tyna Eloundou, Sam Manning, Pamela Mishkin, and Daniel Rock.
\newblock {GPTs are GPTs: Labor market impact potential of LLMs}.
\newblock \emph{Science}, 384\penalty0 (6702):\penalty0 1306--1308, 2024.
\newblock \doi{10.1126/science.adj0998}.
\newblock URL \url{https://doi.org/10.1126/science.adj0998}.

\bibitem[{Eurostat}(2026{\natexlab{a}})]{eurostat_ict}
{Eurostat}.
\newblock {Employed ICT Specialists by Age (\texttt{isoc\_sks\_itspa})}.
\newblock Statistical Office of the European Union, 2026{\natexlab{a}}.
\newblock URL
  \url{https://ec.europa.eu/eurostat/databrowser/view/isoc_sks_itspa/default/table}.

\bibitem[{Eurostat}(2026{\natexlab{b}})]{eurostat_jvs}
{Eurostat}.
\newblock {Job Vacancy Statistics by NACE Rev.~2 Activity
  (\texttt{jvs\_q\_nace2})}.
\newblock Statistical Office of the European Union, 2026{\natexlab{b}}.
\newblock URL
  \url{https://ec.europa.eu/eurostat/databrowser/view/jvs_q_nace2/default/table}.

\bibitem[{Eurostat}(2026{\natexlab{c}})]{eurostat_pop}
{Eurostat}.
\newblock {Population on 1 January by Age and Sex (\texttt{demo\_pjan})}.
\newblock Statistical Office of the European Union, 2026{\natexlab{c}}.
\newblock URL
  \url{https://ec.europa.eu/eurostat/databrowser/view/demo_pjan/default/table}.

\bibitem[{Finnish National Agency for Education (Opetushallitus) and Ministry
  of Education and Culture}(2026)]{fin_vipunen}
{Finnish National Agency for Education (Opetushallitus) and Ministry of
  Education and Culture}.
\newblock {Education Statistics Finland (Vipunen): Higher Education
  Applications and Admissions}, 2026.
\newblock URL \url{https://vipunen.fi/en-gb/}.

\bibitem[Freeman(1976)]{freeman1976cobweb}
Richard~B. Freeman.
\newblock {A Cobweb Model of the Supply and Starting Salary of New Engineers}.
\newblock \emph{Industrial and Labor Relations Review}, 29\penalty0
  (2):\penalty0 236--248, 1976.
\newblock \doi{10.1177/001979397602900204}.
\newblock URL \url{https://doi.org/10.1177/001979397602900204}.

\bibitem[Gmyrek et~al.(2023)Gmyrek, Berg, and Bescond]{gmyrek2023generative}
Pawel Gmyrek, Janine Berg, and David Bescond.
\newblock Generative {AI} and jobs: A global analysis of potential effects on
  job quantity and quality.
\newblock ILO Working Paper~96, International Labour Organization, 2023.

\bibitem[Gmyrek et~al.(2025)Gmyrek, Berg, Kami{\'n}ski, Konopczy{\'n}ski,
  {\L}adna, Nafradi, Ros{\l}aniec, and Troszy{\'n}ski]{gmyrek2025generative}
Pawel Gmyrek, Janine Berg, Karol Kami{\'n}ski, Filip Konopczy{\'n}ski,
  Agnieszka {\L}adna, Balint Nafradi, Konrad Ros{\l}aniec, and Marek
  Troszy{\'n}ski.
\newblock Generative {AI} and jobs: A refined global index of occupational
  exposure.
\newblock ILO Working Paper 140, International Labour Organization, 2025.

\bibitem[Handa et~al.(2025)Handa, Tamkin, McCain, Huang, Durmus, Heck, Mueller,
  Hong, Ritchie, Belonax, Troy, Amodei, Kaplan, Clark, and
  Ganguli]{handa2025economic}
Kunal Handa, Alex Tamkin, Miles McCain, Saffron Huang, Esin Durmus, Sarah Heck,
  Jared Mueller, Jerry Hong, Stuart Ritchie, Tim Belonax, Kevin~K. Troy, Dario
  Amodei, Jared Kaplan, Jack Clark, and Deep Ganguli.
\newblock {Which Economic Tasks are Performed with AI? Evidence from Millions
  of Claude Conversations}.
\newblock \emph{arXiv preprint arXiv:2503.04761}, 2025.
\newblock \doi{10.48550/arXiv.2503.04761}.
\newblock URL \url{https://arxiv.org/abs/2503.04761}.

\bibitem[Hartnett(2026)]{quanta2026tao}
Kevin Hartnett.
\newblock {How Terry Tao Became an Evangelist for AI in Math}.
\newblock Quanta Magazine, June 2026.
\newblock Published June 8, 2026.

\bibitem[Iscenko and Curto~Millet(2026)]{iscenko}
Zanna Iscenko and Fabien Curto~Millet.
\newblock {Looking for the Ladder: Is AI Impacting Entry-Level Jobs?}
\newblock Report, Economic Innovation Group, January 2026.
\newblock URL
  \url{https://eig.org/looking-for-the-ladder-is-ai-impacting-entry-level-jobs/}.

\bibitem[Iscenko et~al.(2026)Iscenko, Strand, Chen, Aimard, Codreanu,
  Sampathkumar, Imas, Jacobs, Muiruri, Mateos-Garcia, Ng, Javed, Martin,
  Ajmeri, Calin, Kim, Millet, and Manyika]{iscenko2026googlesaieconomy}
Zanna Iscenko, Scott Strand, Yiyuan Chen, Guillaume Aimard, Mihai Codreanu,
  Vivek Sampathkumar, Alex Imas, Julian Jacobs, Evalyne Muiruri, Juan
  Mateos-Garcia, Jia~Jen Ng, Samirah Javed, Josh Martin, Omar Ajmeri, Denis
  Calin, Andrew Kim, Fabien~Curto Millet, and James Manyika.
\newblock Google's ai \& economy atlas v1.0: Mapping gemini usage in the
  economy, 2026.
\newblock URL \url{https://arxiv.org/abs/2608.00038}.

\bibitem[{Joint University Programmes Admissions System
  (JUPAS)}(2026)]{hkg_jupas}
{Joint University Programmes Admissions System (JUPAS)}.
\newblock {JUPAS Admission Figures and Statistical Information}.
\newblock JUPAS Office, Hong Kong, 2026.
\newblock URL \url{https://www.jupas.edu.hk/en/page/detail/3667/}.

\bibitem[Kirkeboen et~al.(2016)Kirkeboen, Leuven, and
  Mogstad]{kirkeboen2016field}
Lars~J. Kirkeboen, Edwin Leuven, and Magne Mogstad.
\newblock {Field of Study, Earnings, and Self-Selection}.
\newblock \emph{The Quarterly Journal of Economics}, 131\penalty0 (3):\penalty0
  1057--1111, 2016.
\newblock \doi{10.1093/qje/qjw019}.
\newblock URL \url{https://doi.org/10.1093/qje/qjw019}.

\bibitem[Klein~Teeselink(2025)]{kleinteeselink2025generative}
Bouke Klein~Teeselink.
\newblock Generative {AI} and labor market outcomes: Evidence from the {United
  Kingdom}.
\newblock Working Paper SSRN 5516798, Social Science Research Network, 2025.
\newblock URL
  \url{https://papers.ssrn.com/sol3/papers.cfm?abstract_id=5516798}.

\bibitem[Lambert and Schindler(2026)]{lambert2026broken}
Peter~John Lambert and Yannick Schindler.
\newblock {The Broken Ladder: AI, Remote Work, and Early-Career Hiring}.
\newblock Warwick Economics Research Paper Series (TWERPS) 1615, University of
  Warwick, 2026.
\newblock URL
  \url{https://warwick.ac.uk/fac/soc/economics/research/workingpapers/2026/twerp_1615-lambert.pdf}.

\bibitem[Lee and Wolpin(2006)]{lee2006intersectoral}
Donghoon Lee and Kenneth~I. Wolpin.
\newblock Intersectoral labor mobility and the growth of the service sector.
\newblock \emph{Econometrica}, 74\penalty0 (1):\penalty0 1--46, 2006.
\newblock \doi{10.1111/j.1468-0262.2006.00648.x}.
\newblock URL \url{https://doi.org/10.1111/j.1468-0262.2006.00648.x}.

\bibitem[Lee et~al.(2026)Lee, Yin, Jia, and Wakslak]{lee2026relying}
Elena~Hayoung Lee, Yidan Yin, Nan Jia, and Cheryl~J. Wakslak.
\newblock {Relying on AI at work reduces self-efficacy, ownership, and meaning
  while active collaboration mitigates the effects}.
\newblock \emph{Scientific Reports}, 16\penalty0 (1), 2026.
\newblock \doi{10.1038/s41598-026-42312-6}.
\newblock URL \url{https://doi.org/10.1038/s41598-026-42312-6}.

\bibitem[Levine and Rubinstein(2017)]{levine2017smart}
Ross Levine and Yona Rubinstein.
\newblock {Smart and Illicit: Who Becomes an Entrepreneur and Do They Earn
  More?}
\newblock \emph{The Quarterly Journal of Economics}, 132\penalty0 (2):\penalty0
  963--1018, 2017.
\newblock \doi{10.1093/qje/qjw044}.
\newblock URL \url{https://doi.org/10.1093/qje/qjw044}.

\bibitem[Mann et~al.(2020)Mann, Denis, Schleicher, Ekhtiari, Forsyth, Liu, and
  Chambers]{mann2020dreamjobs}
Anthony Mann, Vanessa Denis, Andreas Schleicher, Hamoon Ekhtiari, Terralynn
  Forsyth, Elvin Liu, and Nick Chambers.
\newblock {Dream Jobs? Teenagers' Career Aspirations and the Future of Work}.
\newblock Technical report, OECD Publishing, Paris, 2020.

\bibitem[{Minist{\`e}re de l'Enseignement sup{\'e}rieur et de la Recherche
  (MESR)}(2025)]{fra_mesr_parcoursup}
{Minist{\`e}re de l'Enseignement sup{\'e}rieur et de la Recherche (MESR)}.
\newblock {Parcoursup Open Data (\texttt{fr-esr-parcoursup})}.
\newblock Government of France, 2025.
\newblock URL
  \url{https://data.enseignementsup-recherche.gouv.fr/explore/dataset/fr-esr-parcoursup/}.

\bibitem[{Minist{\'e}rio da Educa{\c{c}}{\~a}o (MEC) and
  INEP}(2025)]{bra_mec_sisu}
{Minist{\'e}rio da Educa{\c{c}}{\~a}o (MEC) and INEP}.
\newblock {Sistema de Sele{\c{c}}{\~a}o Unificada (SISU) Open Data}.
\newblock Government of Brazil, Dados Abertos, 2025.
\newblock URL \url{https://dadosabertos.mec.gov.br/sisu}.

\bibitem[{Ministerio de Ciencia, Innovaci{\'o}n y
  Universidades}(2025)]{esp_siiu}
{Ministerio de Ciencia, Innovaci{\'o}n y Universidades}.
\newblock {Sistema Integrado de Informaci{\'o}n Universitaria (SIIU)}.
\newblock Government of Spain, 2025.
\newblock URL \url{https://estadisticas.universidades.gob.es/}.

\bibitem[{Ministerio de Educaci{\'o}n Nacional (MEN)}(2025)]{col_men_snies}
{Ministerio de Educaci{\'o}n Nacional (MEN)}.
\newblock {Sistema Nacional de Informaci{\'o}n de la Educaci{\'o}n Superior
  (SNIES): Bases Consolidadas}.
\newblock Government of Colombia, 2025.
\newblock URL
  \url{https://snies.mineducacion.gov.co/portal/ESTADISTICAS/Bases-consolidadas/}.

\bibitem[{Ministry of Education, Culture, Sports, Science and Technology
  (MEXT)}(2025)]{jpn_mext_estat}
{Ministry of Education, Culture, Sports, Science and Technology (MEXT)}.
\newblock {School Basic Survey (Gakko Kihon Chosa)}.
\newblock Portal Site of Official Statistics of Japan (e-Stat), 2025.
\newblock URL
  \url{https://www.e-stat.go.jp/stat-search/files?toukei=00400001&tstat=000001011528}.

\bibitem[{Ministry of Education, Religious Affairs and Sports
  (YPAITHA)}(2026)]{grc_ypaitha}
{Ministry of Education, Religious Affairs and Sports (YPAITHA)}.
\newblock {Panhellenic Examination Cutoffs and Candidate Preference Statistics
  Archive}.
\newblock Hellenic Republic, 2026.
\newblock URL
  \url{https://www.minedu.gov.gr/panelladikes-eksetaseis-pistopoiitika/baseis-an}.

\bibitem[{Ministry of Education, Sport and Youth (MOEC)}(2026)]{cyp_moec}
{Ministry of Education, Sport and Youth (MOEC)}.
\newblock {Pancyprian Examinations Pre-Exam and Seat Allocation Statistical
  Bulletins (2017--2026)}.
\newblock Republic of Cyprus, Examinations Service, 2026.
\newblock URL \url{https://enimerosi.moec.gov.cy/ypp}.
\newblock Bulletin entry IDs ypp5779a--ypp20271f.

\bibitem[{Ministry of Higher Education, Science and Innovation}(2026)]{svn_evs}
{Ministry of Higher Education, Science and Innovation}.
\newblock {Higher Education Application and Information Portal (eVS)}.
\newblock Republic of Slovenia, 2026.
\newblock URL \url{https://portal.evs.gov.si/}.

\bibitem[Mok(2026)]{guardian2026nascent}
Aaron Mok.
\newblock {Nascent tech, real fear: how AI anxiety is upending career
  ambitions}.
\newblock The Guardian, February 2026.
\newblock URL
  \url{https://www.theguardian.com/technology/2026/feb/20/nascent-tech-real-fear-how-ai-anxiety-is-upending-career-ambitions}.
\newblock Published February 20, 2026.

\bibitem[Murray and Strauss(2025)]{murray2025is}
Clara Murray and Delphine Strauss.
\newblock {Is AI killing graduate jobs?}
\newblock Financial Times, July 2025.
\newblock Published July 24, 2025.

\bibitem[Musset and Mytna~Kurekova(2018)]{musset2018working}
Pauline Musset and Lucia Mytna~Kurekova.
\newblock {Working it out: Career Guidance and Employer Engagement}.
\newblock OECD Education Working Papers 175, OECD Publishing, 2018.
\newblock URL \url{https://doi.org/10.1787/51c9d18d-en}.

\bibitem[{National Center for O*NET Development}(2024)]{onet2024database}
{National Center for O*NET Development}.
\newblock {O*NET 29.1 Database and 2010--2019 SOC Crosswalk}.
\newblock U.S. Department of Labor, Employment and Training Administration,
  2024.
\newblock URL \url{https://www.onetcenter.org/database.html}.

\bibitem[{National Institution for Academic Degrees and Quality Enhancement of
  Higher Education (NIAD-QE)}(2026)]{jpn_niadqe}
{National Institution for Academic Degrees and Quality Enhancement of Higher
  Education (NIAD-QE)}.
\newblock {University Basic Information Table 8-D (National and Public
  Universities)}.
\newblock NIAD-QE Portal, Japan, 2026.
\newblock URL \url{https://portal.niad.ac.jp/ptrt/table.html}.

\bibitem[{Norwegian Directorate for Higher Education and Skills
  (HK-dir)}(2026)]{nor_hkdir_dbh}
{Norwegian Directorate for Higher Education and Skills (HK-dir)}.
\newblock {Database for Statistics on Higher Education (DBH) and Samordna
  Opptak}.
\newblock Government of Norway, 2026.
\newblock URL \url{https://dbh.hkdir.no/}.

\bibitem[{OECD}(2016)]{oecd2016pisa2015}
{OECD}.
\newblock {PISA 2015 Database}.
\newblock Organisation for Economic Co-operation and Development, 2016.
\newblock URL
  \url{https://www.oecd.org/en/data/datasets/pisa-2015-database.html}.

\bibitem[{OECD}(2019)]{oecd2019pisa2018}
{OECD}.
\newblock {PISA 2018 Database}.
\newblock Organisation for Economic Co-operation and Development, 2019.
\newblock URL
  \url{https://www.oecd.org/en/data/datasets/pisa-2018-database.html}.

\bibitem[{OECD}(2023)]{oecd2023pisa2022}
{OECD}.
\newblock {PISA 2022 Database}.
\newblock Organisation for Economic Co-operation and Development, 2023.
\newblock URL
  \url{https://www.oecd.org/en/about/programmes/pisa/pisa-data/pisa-2022-database.html}.

\bibitem[{OECD}(2026)]{oecd2026pisa2025}
{OECD}.
\newblock {PISA 2025 Database}.
\newblock Organisation for Economic Co-operation and Development, 2026.
\newblock URL
  \url{https://www.oecd.org/en/about/programmes/pisa/pisa-data/pisa-2025-database.html}.
\newblock Licensed under CC BY 4.0.

\bibitem[{Oktat{\'a}si Hivatal (Educational Authority)}(2026)]{hun_felvi}
{Oktat{\'a}si Hivatal (Educational Authority)}.
\newblock {Higher Education Admissions Statistics (Felvi.hu)}.
\newblock Government of Hungary, 2026.
\newblock URL \url{https://www.felvi.hu/felveteli/ponthatarok_statisztikak}.

\bibitem[Patnaik et~al.(2021)Patnaik, Wiswall, and Zafar]{patnaik2021college}
Arpita Patnaik, Matthew Wiswall, and Basit Zafar.
\newblock {College Majors}.
\newblock In Brian~P. McCall, editor, \emph{The Routledge Handbook of the
  Economics of Education}, pages 415--457. Routledge, 2021.

\bibitem[{Pew Research Center}(2025)]{pew2025ai}
{Pew Research Center}.
\newblock {How the U.S. Public and AI Experts View Artificial Intelligence}.
\newblock Report, Pew Research Center, April 2025.
\newblock URL
  \url{https://www.pewresearch.org/internet/2025/04/03/how-the-us-public-and-ai-experts-view-artificial-intelligence/}.

\bibitem[Porzio et~al.(2022)Porzio, Rossi, and Santangelo]{porzio2022human}
Tommaso Porzio, Federico Rossi, and Gabriella Santangelo.
\newblock The human side of structural transformation.
\newblock \emph{American Economic Review}, 112\penalty0 (8):\penalty0
  2774--2814, 2022.
\newblock \doi{10.1257/aer.20201198}.
\newblock URL \url{https://doi.org/10.1257/aer.20201198}.

\bibitem[Raj et~al.(2026)Raj, Berg, and Seamans]{raj2026artificial}
Manav Raj, Justin~M. Berg, and Rob Seamans.
\newblock {The artificial intelligence disclosure penalty: Humans persistently
  devalue AI-generated creative writing}.
\newblock \emph{Journal of Experimental Psychology: General}, 155\penalty0
  (4):\penalty0 896--915, 2026.
\newblock \doi{10.1037/xge0001889}.
\newblock URL \url{https://doi.org/10.1037/xge0001889}.

\bibitem[Reif et~al.(2025)Reif, Larrick, and Soll]{reif2025evidence}
Jessica~A. Reif, Richard~P. Larrick, and Jack~B. Soll.
\newblock {Evidence of a social evaluation penalty for using AI}.
\newblock \emph{Proceedings of the National Academy of Sciences}, 122\penalty0
  (19), 2025.
\newblock \doi{10.1073/pnas.2426766122}.
\newblock URL \url{https://doi.org/10.1073/pnas.2426766122}.

\bibitem[Roose(2025)]{roose2025for}
Kevin Roose.
\newblock {For Some Recent Graduates, the A.I. Job Apocalypse May Already Be
  Here}.
\newblock The New York Times, May 2025.
\newblock Published May 30, 2025.

\bibitem[Sikora and Pokropek(2012)]{sikora2012gender}
Joanna Sikora and Artur Pokropek.
\newblock {Gender segregation of adolescent science career plans in 50
  countries}.
\newblock \emph{Science Education}, 96\penalty0 (2):\penalty0 234--264, 2012.
\newblock \doi{10.1002/sce.20479}.
\newblock URL \url{https://doi.org/10.1002/sce.20479}.

\bibitem[{Statistical Office of the Republic of Slovenia
  (SURS)}(2026)]{svn_surs}
{Statistical Office of the Republic of Slovenia (SURS)}.
\newblock {SiStat Database: Tertiary Education Enrolment Statistics}, 2026.
\newblock URL \url{https://pxweb.stat.si/}.

\bibitem[{Uddannelses- og Forskningsstyrelsen}(2026)]{dnk_ufsn_kot}
{Uddannelses- og Forskningsstyrelsen}.
\newblock {Den Koordinerede Tilmelding (KOT) Hovedtal}.
\newblock Danish Agency for Higher Education and Science, 2026.
\newblock URL
  \url{https://ufsn.dk/statistik/soegning-og-optag-paa-videregaaende-uddannelser/grundtal-om-soegning-og-optagelse/kot-hovedtal/}.

\bibitem[{UNESCO Institute for Statistics}(2015)]{unesco2015iscedf}
{UNESCO Institute for Statistics}.
\newblock \emph{{International Standard Classification of Education: Fields of
  Education and Training 2013 (ISCED-F 2013)}}.
\newblock UNESCO Institute for Statistics, Montreal, 2015.

\bibitem[{United Nations, Department of Economic and Social Affairs, Population
  Division}(2024)]{un2024wpp}
{United Nations, Department of Economic and Social Affairs, Population
  Division}.
\newblock {World Population Prospects 2024}, 2024.
\newblock URL \url{https://population.un.org/wpp/}.

\bibitem[{Universidad de El Salvador (UES)}(2026)]{slv_ues_saa}
{Universidad de El Salvador (UES)}.
\newblock {Estad{\'i}sticas de Ingreso Universitario: Oferta y Demanda}.
\newblock Secretar{\'i}a de Asuntos Acad{\'e}micos (SAA), 2026.
\newblock URL
  \url{https://saa.ues.edu.sv/estadisticas_ingreso/ingreso-universitario-oferta-y-demanda}.

\bibitem[{Universitets- och h{\"o}gskoler{\aa}det (UHR)}(2026)]{swe_uhr}
{Universitets- och h{\"o}gskoler{\aa}det (UHR)}.
\newblock {Antagningsstatistik (Higher Education Admissions Statistics)}.
\newblock Swedish Council for Higher Education, 2026.
\newblock URL
  \url{https://www.uhr.se/studier-och-antagning/antagningsstatistik/}.

\bibitem[{Universities and Colleges Admissions Service
  (UCAS)}(2025)]{gbr_ucas_2025}
{Universities and Colleges Admissions Service (UCAS)}.
\newblock {UCAS Undergraduate End of Cycle Data Resources 2025 (2019--2025
  Sector CSVs)}.
\newblock UCAS, United Kingdom, 2025.
\newblock URL
  \url{https://www.ucas.com/data-and-analysis/undergraduate-statistics-and-reports/ucas-undergraduate-end-of-cycle-data-resources-2025}.
\newblock Data and analysis CSVs licensed under CC BY 4.0.

\bibitem[{University Grants Committee (UGC)}(2026)]{hkg_ugc}
{University Grants Committee (UGC)}.
\newblock {Higher Education Statistical Portal}.
\newblock Hong Kong Special Administrative Region, 2026.
\newblock URL \url{https://www.ugc.edu.hk/eng/ugc/index.html}.

\bibitem[{U.S. Bureau of Labor Statistics}(2012)]{bls2012crosswalk}
{U.S. Bureau of Labor Statistics}.
\newblock {2010 SOC to ISCO-08 Occupational Crosswalk}.
\newblock U.S. Department of Labor, 2012.
\newblock URL \url{https://www.bls.gov/soc/soccrosswalks.htm}.

\bibitem[Vossos et~al.(2026)Vossos, Andronic, Klein~Teeselink, and
  Akileswaran]{vossos2026artificial}
Aristotle Vossos, Andrei Andronic, Bouke Klein~Teeselink, and Kartik
  Akileswaran.
\newblock {Artificial Intelligence and the Future Supply of Skills: Evidence
  from UK University Applications}.
\newblock Working Paper SSRN 7354159, Social Science Research Network, 2026.
\newblock URL
  \url{https://papers.ssrn.com/sol3/papers.cfm?abstract_id=7354159}.

\bibitem[Wiswall and Zafar(2015)]{wiswall2015determinants}
Matthew Wiswall and Basit Zafar.
\newblock {Determinants of College Major Choice: Identification using an
  Information Experiment}.
\newblock \emph{The Review of Economic Studies}, 82\penalty0 (2):\penalty0
  791--824, 2015.
\newblock \doi{10.1093/restud/rdu044}.
\newblock URL \url{https://doi.org/10.1093/restud/rdu044}.

\bibitem[Wu et~al.(2025)Wu, Liu, Ruan, Chen, and Xie]{wu2025human}
Suqing Wu, Yukun Liu, Mengqi Ruan, Siyu Chen, and Xiao-Yun Xie.
\newblock {Human-generative AI collaboration enhances task performance but
  undermines human's intrinsic motivation}.
\newblock \emph{Scientific Reports}, 15\penalty0 (1), 2025.
\newblock \doi{10.1038/s41598-025-98385-2}.
\newblock URL \url{https://doi.org/10.1038/s41598-025-98385-2}.

\bibitem[Zimmerman(2019)]{zimmerman2019elite}
Seth~D. Zimmerman.
\newblock {Elite Colleges and Upward Mobility to Top Jobs and Top Incomes}.
\newblock \emph{American Economic Review}, 109\penalty0 (1):\penalty0 1--47,
  2019.
\newblock \doi{10.1257/aer.20171019}.
\newblock URL \url{https://doi.org/10.1257/aer.20171019}.

\end{thebibliography}
